\documentclass[a4paper,11pt]{article}
\usepackage{jheppub} 
\pdfoutput=1
\usepackage{mlmodern}
\usepackage{microtype}

\title{\boldmath A supergravity perspective on radial cutoff in $\mathrm{AdS}_3$}

\author[1,2]{Lucas S. Sousa}
\affiliation[1]{ICTP-SAIFR, R. Dr. Bento T. Ferraz 271, Bl. II, Sao Paulo 01140-070, SP, Brazil}
\affiliation[2]{Instituto de Fisica Teorica, UNESP-Universidade Estadual Paulista,\\
R. Dr. Bento T. Ferraz 271, Bl. II, Sao Paulo, 01140-070, SP, Brazil}

\emailAdd{santos.sousa@unesp.br}

\abstract{We investigate the double T-dual of R-R supported $\overline{\mathrm{AdS}}_3$ within the fundamental domain of T-duality, enclosed by the self-dual radius $r_*=L$. Since the dilaton diverges at $r=0$, we introduce bound-state strings to regularize the background. We find that the resulting background admits two alternative constructions, either by introducing a constant field $|B_2|=b$ and performing a double T-duality along $\overline{\mathrm{AdS}_3}$, or by applying a TsT directly to $\mathrm{AdS}_3$ with parameter $\eta =b$. This provides a new perspective on TsT deformations, highlighting the distinct responses of pure NS-NS and R-R supported backgrounds to the same transformation. 

The resulting geometry interpolates between two asymptotically $\mathrm{AdS}_3$ related by double T-duality, with the self-dual radius acting as a natural holographic cutoff. It exhibits Generalized Conformal Symmetry (GCS), which leads to the trace relation $T^\mu_{\;\mu}=-2\eta\mathcal{O}_\eta$ for the energy-momentum tensor. Imposing mixed boundary conditions on the fields at the cutoff preserves a Virasoro $\times$ Virasoro Asymptotic Symmetry Group (ASG), with central charge $c=\frac{3L}{G}$. In addition to these supergravity features, the leading contribution to the dual operator $\mathcal{O}$ exhibits key properties characteristic of the $\mathrm{T\bar T}$ deformation: it is irrelevant with mass dimension $[\mathcal{O}]=4$, preserves supersymmetry, integrability and is non-local near the cutoff scale. Our results offer a supergravity perspective on the connection between TsT transformations, $\mathrm{T\bar T}$ and its single-trace variant, and holographic cutoffs.}

\begin{document}
\maketitle
\flushbottom

\section{Introduction and motivation}

Since Maldacena proposed his conjecture in~\cite{Maldacena1997}, a large number of holographic models have been developed. Despite the simplicity of working with classical supergravity models, finding solutions to the equations of motion remains a nontrivial task. For that reason, researchers are generally interested in finding solutions for small deviations or deformations of previously known models. For example, the Conifold~\cite{Klebanov1998} can be seen as a deformation of the $D_3$ brane supergravity solution. Such studies of deformations provide useful toy models that reveal new tools and provide insights into how a physical effect in the supergravity model is described on the Yang-Mills dual side.

In this context, a useful method for deforming models in ten-dimensional supergravity was proposed by Maldacena and Lunin~\cite{Lunin2005}, subsequently formulated in detail by Frolov~\cite{Frolov_2005}. 

Originally, Lunin and Maldacena realized that an $\mathrm{SL}(2,\mathbb{R})$ transformation preserving the $U(1) \times U(1)$ isometries of an internal torus on $S^5$ is dual to an $\mathcal{N}=1, d=4$ SYM model obtained by Leigh and Strassler~\cite{Leigh_1995} by marginally deforming the superpotential $\mathcal{W}$ of $\mathcal{N}=4$ SYM. That transformation on the supergravity background is obtained by applying a TsT (T-duality, S-shift, T-duality) over a pair of isometric coordinates $(\xi_1, \xi_2)_{\gamma}$, where $\gamma$ denotes the deformation parameter. Frolov generalized this deformation by applying three TsT over $S^5$~\cite{Frolov_2005}, generating a background that is dual to a theory that is neither supersymmetric nor conformal.

Several deformed models have been studied in that direction, but the general procedure is the same~\cite{Frolov_2005,Lunin2005,Leigh_1995,Delduc2013,Sfetsos2013,Zamolodchikov2004}. One proposes a deformation on the supergravity side and tries to identify the corresponding operation on the gauge side. There are exceptions, however, and the most prominent example is the $\mathrm{T\bar{T}}$ proposed by Zamolodchikov~\cite{Zamolodchikov2004}. The deformation is defined for $d=2$ models, is irrelevant, integrable and supersymmetric. The dual of that deformation on the supergravity side remains an open question, and the two most prominent proposals are the cutoff proposal in pure Einstein gravity and the single-trace variant in pure NS-NS $\mathrm{AdS}_3$, which we now explain in turn. 

The authors of~\cite{McGough2016} noticed that the deformed metric and the deformed energy-momentum tensor derived by the $O_{T\bar{T}}$ on the $\mathrm{CFT}_2$ follow the same structure one would obtain by imposing a cutoff at finite radius $r_c$ in $\mathrm{AdS}_3$. The spectrum and the speed of sound also follow from that perspective, matching what one would expect from the $\mathrm{CFT}_2$ side. There are still some loose points on that duality. The location of the cutoff and the motivation for it are not entirely clear, aside from the apparent paradox associated with it, as the cutoff is in contradiction with the UV completeness of $\mathrm{T\bar{T}}$~\cite{GuicaTT}, since $\mathrm{T\bar{T}}$ is universal and integrable, which is expected to hold for any energy. Furthermore, Guica and collaborators~\cite{Guica2019} showed that the bulk cutoff can be reinterpreted as a ``mirage'' of boundary condition on-shell at infinity, and the introduction of matter fields undermines the claim that $Z_{T\bar{T}} = Z(r<\mu_c)$. Thus, establishing a precise correspondence between the $T\bar{T}$ deformation and a gravitational model, particularly in the more challenging context of supergravity, remains an open problem.

In contrast with that, there is a better-established duality map involving a single-trace variant of the $\mathrm{T\bar{T}}$, $\mathcal{O} = \sum_i T_i \bar{T}_i$, when the undeformed $\mathrm{CFT}_2$ is a symmetric product, $\mathcal{M}^p/S^p$. The dual model is not only a supergravity solution, as shown in~\cite{Giveon2017}, but it is fully obtained by applying a $\mathrm{TsT}$ to $\mathrm{AdS}_3 \times S^3 \times T^4$ with the only non-vanishing fields being of NS-NS type. Although not strictly dual to $\mathrm{T\bar{T}}$, we can draw on useful insights and lessons from that duality. The main difficulty generalizing the $\mathrm{TsT}/\sim\mathrm{T\bar{T}}$ correspondence lies in the fact that pure NS-NS solutions are particularly special, since they are fully described by a sigma-model (world-sheet) action. It is important to mention that attempts in the literature towards a generalization of the $\mathrm{T\bar{T}}$ operator for higher dimensional models have been made~\cite{Taylor2018,Bonelli2018}, including its connection with TsT and Penrose limits~\cite{Barbosa2025,Nastase2022J}. 

In the present paper, we take a further step toward the goal of obtaining a complete holographic description of $\mathrm{T\bar{T}}$. We explore the structure of the TsT deformed $\mathrm{AdS}_p$, making contact with both the pure NS-NS $\mathrm{AdS}$ and the cutoff on pure Einstein.

\section{Summary of the main results}

In the paper, we show that a cutoff can be motivated by a double T-duality on $\mathrm{AdS}_3$, which is explored in Section~\ref{smoothing the t}. The double T-dual background is divergent, as can be seen by the diverging dilaton,
\begin{equation}\begin{aligned}
e^{2 \phi} = \frac{e^{2 \phi_0}}{r^4/L^4}.
\end{aligned}\end{equation}
We resolve the singularity by adding a bound-state string encircling the $r=0$ position, which is equivalent to introduce fields parallel to the T-dual coordinates (Section~\ref{resolved}) and a radial factor $p(r)$ on the fields. The final solution could be obtained by applying a chain of transformations on the T-dual, $\mathrm{T_1 T_2 B_{12}}$. 

In fact, we find that this construction is also equivalent to applying a $\mathrm{TsT}$ over $\mathrm{AdS}_3$, as we show in a subsection on~\ref{resolved}. This motivates us to examine the TsT deformation from a different viewpoint, via the equivalence~\eqref{e1},
\begin{equation}
    \begin{aligned}
        T_i s_{ji}^{(\eta)} T_i  = T_i T_j B T_j T_i \Big |_{|B|= |\eta|}.
    \end{aligned}
\end{equation}
We demonstrated it in Section~\ref{equivalence}, supported by the paper~\cite{Osten2016}, where the authors proposed (although only in the world-sheet level) that shifting a coordinate in the dual background is equivalent to turning on a constant $B$. We prove it by using the Buscher rules for any supergravity fields (not only for $g,B$ by $O(d,d)$, but the whole content of fields). 

This new perspective on TsT provides useful insights into its applicability to a broader class of backgrounds. In fact, if we attempt to apply the same procedure for the pure NS-NS $\mathrm{AdS}_3$, the double T-duality gives a diverging background, since
\begin{equation}
    \begin{aligned}
        B_{tx}^2 + g_{tt} g_{xx} = 0.        
    \end{aligned}
\end{equation}
This is explored in detail in Section~\ref{NS-NS}. That can be seen as one of the reasons TsT acts differently on different S-dualized backgrounds and why the pure NS-NS background eliminates the need for a cutoff.

The deformed background can be studied from two points of view, since a constant $B$ field only has topological effects. We can either leave $\eta$ free, in which case it gives the fixed radius $r_* = \frac{L}{\sqrt{\eta}}$, or we can absorb $\eta$ into the $\mathrm{AdS}$ coordinates, with the effect of TsT being encoded in topological data (modifying the period of the internal coordinates of the torus, etc) and $r_* = L$. While the former is more intuitive and provides useful insights on the dual operator and the cutoff, the latter is more proper to perform calculation.

We show in Section~\ref{beyond the t} that the UV of our solution is simple the double T-dual of the IR, with an additional constant Kalb-Ramond field. That leads to an interesting perspective. Under the $\mathbb{Z}_2$ transformation $r \to \frac{L^2}{r \eta}$, the boundary and the horizon are exchanged. Since the metric is invariant under this transformation, however, the two asymptotic regions cannot be distinguished geometrically, and it is therefore not immediately clear which radial limit should be identified with the boundary and which with the horizon. From the double perspective the deformation is relevant ($r \to \infty$,~\eqref{ds} returns to the double T model) as it grows at the IR, while from $\mathrm{AdS}$ perspective the deformation is irrelevant since it grows on the UV.

This interesting boomerang behavior was also observed in the paper by Maldacena and Russo~\cite{Maldacena1999}, although they didn't explore it further. The background is similar to a Janus holographic model defined in~\cite{Bak2003}, where the asymptotics are also $\mathrm{AdS}$ and separated by an interface where the $\mathrm{CFT}_2$ lives, separating the two asymptotic regions. Unlike the Janus description, our asymptotic regions are closely related by bosonic T-dualities. The interface in our model is located above the fixed radius $r_*$, separating the two descriptions. Following the proposal of~\cite{McGough2016}, since $\lim_{\eta \to 0} r_* \to \infty$, we interpret this as the boundary having been brought into the bulk.

We show in Section~\ref{dual operator} that the deformed model~\eqref{ds} has a generalized conformal symmetry (GCS) of the form $(r,x,\eta) \to (\frac{r}{\lambda}, \lambda x, \lambda^2 \eta)$, with $\eta$ playing the role of the coupling in GCS. Then, $[\eta] = -2$. Because the model is a smooth deformation of conformal $\mathrm{CFT}$, we show that
\begin{equation}
    \begin{aligned}
        T_{\mu}^{\mu} = - 2 \eta \mathcal{O}_{\eta},
    \end{aligned}
\end{equation}
which implies $[\mathcal{O}_{\eta}]=4$. The deformation breaks the conformal symmetry in a well-behaved way. We show in Section~\ref{int and non-l} the deformation is integrable with non-locality growing near the interface, which is expected for a $\mathrm{T\bar{T}}$. Since supersymmetry is preserved in the UV (Appendix~\ref{SUSY}), we expect it to be preserved throughout the entire RG flow.

Finally, in Section~\ref{bounds} we impose mixed conditions for the fields, implying
\begin{equation}
    \begin{aligned}
        \delta S = 0 + O(\Delta r),
    \end{aligned}
\end{equation}
with $\Delta r = r-r_*$. This is achieved by requiring the fields to satisfy the following boundary conditions,
\begin{equation}
    \begin{aligned}
        g_{ij}^{i = j} = \frac{r^2/L^2}{1 + r^4/L^4} e^{2 \omega(x,y)} \eta_{ij} + O(1) \quad g_{ij}^{i \neq j} = O(\Delta r), \quad
        g_{ri} = O(\Delta r), \\
        g_{rr}= 1+ O(\Delta r),\quad
        \delta e^{2 \phi} = - \frac{1}{2} e^{2 \phi_0}  (T'_-(x^-) + T_+'(x^+)) + O(\Delta r^2), \\
        \delta B_{tx} = O(\Delta r).
    \end{aligned}
\end{equation}
Which is generated by the set of vectors,
\begin{equation}
    \begin{aligned}
        \xi^+ =  T_+(x^+) -  T''_-(x^-) f(r) + O(\Delta r^2), \quad 
        \xi^-  =T_-(x^-) - T''_+(x^+) f(r)+ O(\Delta r^2), \\ 
        \xi^r = -\frac{r}{2} (T'_-(x^-) + T_+'(x^+))+ O(\Delta r^2),
    \end{aligned}
\end{equation}
where $f(r) \sim O(\Delta r)$.

We construct a modified energy-momentum tensor $\hat{T}$ from the Brown–York tensor $T_{ij}$, such that it is both conserved and traceless, and use it to obtain the conserved charges. From them, we can find the $\mathrm{Virasoro} \times \mathrm{Virasoro}$ algebra with a central charge $c =\frac{3L}{G}$, twice the value of the undeformed $\mathrm{CFT}_2$.

\section{$\mathrm{T \bar{T}}$/Boundary-to-the-Bulk review}

The model used by the authors of~\cite{McGough2016} to propose the duality between $\mathrm{T \bar{T}}$ and the cutoff is a $d=3$ pure Einstein gravity, with $\mathrm{AdS}_3$ being a solution of it. Consequently, more generic fields such as $\phi, B_2$ are not present.

They proposed that the $\mathrm{T \bar{T}}$ deformation on the $\mathrm{CFT}_2$ is the QFT equivalent of introducing a radial cutoff at $r = \frac{1}{\sqrt{\mu_c}}$ on the supergravity, where $\mu_c$ is related to the $\lambda$ parameter of $\mathrm{T\bar{T}}$, with dimensions $[\lambda]=-2$. This is equivalent to moving the boundary to the bulk, although as a consequence we need to introduce a counterterm on the Einstein action.

Let us briefly review it. Let $S^{\lambda}$ be the deformed Lagrangian, with a deformation term $\delta S^{\lambda}_{\mathrm{T\bar{T}}} = \lambda \int d^2 x \; \mathrm{T} \bar{\mathrm{T}}$. Since it is linear in $\lambda$, we have the following relation between the actions of the deformed model,
\begin{equation}
    \label{TT12}
\begin{aligned}
S^{\lambda + \Delta \lambda} = S^{\lambda} + \Delta \lambda \; S_{\mathrm{T\bar{T}}}.
\end{aligned}
\end{equation}
For conformal models, $\mathrm{T \bar{T}} = \det T$, and therefore we can write $\delta S$ as
\begin{equation}
    \label{TT13}
\begin{aligned}
(S)_{\mathrm{T\bar{T}}} =- \frac{1}{2} \int d^2 x \sqrt{\gamma} (T^{ab} T_{ab} - T^2).
\end{aligned}
\end{equation}
But the energy-momentum tensor is defined as 
\begin{equation}
    \label{TT14}
\begin{aligned}
\delta S^{\lambda} = -\frac{1}{2} \int d^2 x T^{ab}_{\quad \lambda} \delta \gamma_{ab} \sqrt{\gamma}.
\end{aligned}
\end{equation}
We can then vary both sides of \eqref{TT12} and substitute \eqref{TT13} to obtain
{\footnotesize\begin{equation}
\begin{aligned}
\frac{1}{2} \int d^2 x \left ( \sqrt{\gamma} T^{ab} \delta \gamma_{ab} \right )_{\lambda+\Delta \lambda} - \frac{1}{2} \int d^2 x \left ( \sqrt{\gamma} T^{ab} \delta \gamma_{ab} \right )_{\lambda} = -\frac{\Delta \lambda }{2} \delta \left ( \int d^2 x \sqrt{\gamma} (T^{ab} T_{ab} - T^2) \right ).
\end{aligned}
\end{equation}}
We can divide both sides by $\Delta \lambda$ and take it to vanish, $\Delta \lambda \to d \lambda$. Then, the above equation reduces to a differential equation,
\begin{equation}
\begin{aligned}
\partial_{\lambda} \left(\int d^2 x \left ( \sqrt{\gamma} T^{ab} \delta \gamma_{ab} \right ) \right)= \delta \left (\int d^2 x \sqrt{\gamma} (T^{ab} T_{ab} - T^2) \right ).
\end{aligned}
\end{equation}
This differential equation was obtained and solved in~\cite{Guica2019}, where they expressed the deformed operators in terms of the undeformed,
\begin{equation}
\label{tt2}
\begin{aligned}
\gamma^{\lambda}_{ab} = \gamma^0_{ab} - 2 \lambda \hat{T}^0_{ab} + \lambda^2 \hat{T}^0_{ap} \hat{T}^0_{\sigma \beta} \gamma^{0 p \sigma}, \quad \hat{T}^{\lambda}_{ab} = \hat{T}^{0}_{ab} - \lambda \hat{T}^{0}_{a p} \hat{T}^0_{\sigma \beta} \gamma^{0 p \sigma},
\end{aligned}
\end{equation}
where $T_{ab} = \hat{T}_{ab} - \gamma\; \mathrm{tr} \hat{T}_{ab}$. To express $\gamma$ fully in terms of the undeformed metric, we first express the general metric in Fefferman-Graham coordinates~\cite{Fefferman2007},
\begin{equation}
\label{tt1}
\begin{aligned}
ds^2 = \frac{dp^2}{4 p^2} + g_{ab} dx^a dx^b.
\end{aligned}
\end{equation}
Then, the perturbation terms in~\eqref{tt1} are of the form $g_{ab} = \frac{g_{ab}^0}{p} + g^2_{ab} + \dots$, and there is a well-known matching between the perturbation $g^2_{ab}$ and the expectation value of the energy-momentum tensor, $g^2_{ab} = 8 \pi G T_{ab}^0$~\cite{deHaro2001}, which allows us to write~\eqref{tt2} as
{\small\begin{equation}
\label{tt3}
\begin{aligned}
\gamma_{ab}^{\lambda} = g^0_{ab} - \frac{1}{4 \pi G} \lambda g^2_{ab} + \frac{\lambda^2}{(8 \pi G)^2} g^2_{a \gamma} g^{0 \gamma \delta} g^2_{\delta \beta}, \quad \hat{T}^{\lambda}_{ab} = \frac{g^2_{ab}}{8 \pi G} - \frac{\lambda}{(8 \pi G)^2} g^2_{a \gamma} g^{0 \gamma \delta} g^2_{\delta \beta}.
\end{aligned}
\end{equation}}
A useful result to understand the cutoff idea was obtained in~\cite{Skenderis1999}, where the authors showed that for a pure gravity solution in $d=3$, the Fefferman expansion truncates at the third term, and then the metric has the exact form
\begin{equation}
\label{tt4}
\begin{aligned}
\gamma^{\lambda}_{ab} = g^{(0)}_{\alpha\beta}
+ \rho g^{(2)}_{\alpha\beta}
+ \frac{\rho^{2}}{4}
g^{(2)}_{\alpha\gamma}
g^{(0)\gamma\delta}
g^{(2)}_{\delta\beta}.
\end{aligned}
\end{equation}
Comparing~\eqref{tt3} with~\eqref{tt4}, if we assume a cutoff at $\rho_c = - \frac{\lambda}{4 \pi G}$, we see there is an exact matching between the deformed metric driven by the $\mathrm{T} \bar{\mathrm{T}}$ operator and the $d=3$ asymptotically $\mathrm{AdS_3}$ metric (for $\lambda <0$). 

Similarly, by computing the Brown-York tensor,
\begin{equation}
    \begin{aligned}
        T_{ij} = - \frac{1}{8 \pi G} (K_{ij} - K g_{ij} ),
    \end{aligned}
\end{equation}
It can be shown that this gives the same expression as the energy-momentum tensor expansion at~\eqref{tt3}.

That Brown-York tensor in Einstein gravity comes from a gravitational theory with boundary $\partial \mathcal{M}$. The Einstein action gets a Gibbons Hawking additional term,
\begin{equation}
    \begin{aligned}
        S' = S + \int_{\partial M} K \sqrt{\gamma} dx,
    \end{aligned}
\end{equation}
where $K$ is the trace of the extrinsic curvature $K_{ij}$, $K = \gamma^{ij} K_{ij}$, and $\gamma_{ij}$ is the induced metric at that boundary.

Despite the proposed finding of a precise matching between quantities, such as the speed of sound and the expansion of  $T_{ij}$ and $\gamma_{ij}$, the interpretation and validity of the cutoff are still debated in the literature. The reason is that $\mathrm{T \bar{T}}$ deformation is universal, i.e., it is solvable and integrable at any energy regime. The holographic proposal however introduces an explicit cutoff, in direct contrast with the completeness property.

\section{Stringy approach}

\subsection{$\mathrm{D1/D5}$ original background}

We follow the analysis in~\cite{Ammon2015}. The near-horizon limit of the $\mathrm{D1/D5}$ background is
\begin{equation} \begin{aligned}
\label{metric1}
ds^2 = \frac{\sqrt{Q_1 Q_5}dr^2}{r^2} - \frac{1}{\sqrt{Q_1 Q_5}} r^2 dt^2 + \frac{1}{\sqrt{Q_1 Q_5}}r^2 dx^2  + \sqrt{Q_1 Q_5} d \Omega_3^2 + \sqrt{\frac{Q_1}{Q_5}} \sum_{i=1}^4 dy_i^2,
\end{aligned} \end{equation}
where $L^2 = \sqrt{Q_1 Q_5}$. The R-R fields are
\begin{equation} \begin{aligned}
\label{f301}
    F_3 = 2 \left(Q_5\mathrm{d Vol}(S_3)+ \frac{1}{Q_1} \mathrm{d Vol'(\mathrm{AdS}_3)} \right),
\end{aligned} \end{equation}
where $\mathrm{dVol}(S_3) = \sin^2\psi\sin\phi_1d\phi_1 \wedge d\phi_2 \wedge d\psi$ and $\mathrm{dVol}'(\mathrm{AdS}_3) = rdr \wedge dt \wedge dx$. The $F_7$ field strength is given by $F_7 =- \star F_3$.

The background is also accompanied by a constant dilaton field,
\begin{equation} \begin{aligned}
    g_s^2 = e^{2 \phi} = \frac{Q_1}{Q_5}.
\end{aligned} \end{equation}
The quantities $Q_1$ and $Q_5$ are fixed by the fluxes of $F_3$ and $F_7$,
\begin{equation}\begin{aligned}
\label{N5}
    N_5 = \int_{S^3} F_3 = 4 \pi^2 \frac{Q_5}{\alpha'^2}, \quad    N_1 = \int_{S^3 \times T^4} F_7 = 4 \pi^2 \frac{Q_1 V_{T_{4}}}{\alpha'^3},
\end{aligned}\end{equation}
where the factors of $\alpha'$ are required to keep $N_i$ dimensionless. It is also common to use a convention in which $N_5$ contains no factors of $2 \pi$, whereas $N_1$ contains a factor of $(2 \pi)^4$.

\subsection{Double T-dual}
\label{smoothing the t}

To generalize the cutoff in the Einstein gravity, we look for a physical motivation for it from a stringy perspective. One possible theoretic motivation for the cutoff is T-duality along a $T^2$ torus. In string theory, a solution compactified on an even-dimensional torus with radius $R$ is dual to a related theory compactified over a torus with radius $\tilde{R} = \frac{\alpha'}{R}$, and the self-dual radius $R_* = \sqrt{\alpha'}$. In this way, the complete set of physically distinct string solutions can be described entirely by $(R_*, \infty)$\cite{Polchinski1998}, while its T-dual can describe the same physics in the $(0,R_*)$ region. As we will show, the radius $R$ associated with the $\mathrm{AdS}$ metric depends on the radial coordinate $r$, the T-duality defines a fundamental domain from $r \in (0,r_*)$.

\paragraph*{T over $t$}

We Wick-rotate the $\mathrm{AdS}_3$ and then T-dualize along complex time $t$. The $tt$ components of the metric is inverted, $g'_{tt} = \frac{1}{g_{tt}}$, and the dilaton transforms as $\phi' = \phi - \frac{1}{2} \log Q_1 Q_5 r^2$. The Buscher rules are summarized in Appendix~\ref{TsT}. For the R-R fields, we obtain
\begin{equation}
    \begin{aligned}
        \tilde{C}_{\mu \nu t} = C_{\mu \nu}, \quad
        \tilde{C}_{\mu} = iC_{\mu t},
    \end{aligned}
\end{equation}
where $\tilde{C}$ denotes the new R-R fields in type IIA, and $C$ denotes the original fields.

\paragraph*{T over $x$}

$T$-dualizing over $x$ gives $g_{xx} \to g_{xx}^{-1}$, and the same contribution for the dilaton, with $B=0$ again. The R-R fields $C'$ are, in terms of old $C$,
\begin{equation}
    \begin{aligned}
        C' = iC_{xt}, \quad
        C'_{t \mu} = C_{\mu x}, \quad
        C'_{\mu_1 \mu_2 t x} = C_{\mu_1 \mu_2}.
    \end{aligned}
\end{equation}
Substituting the explicit expressions from~\eqref{f301}, we obtain
\begin{equation}
\label{c1c2c3}
    \begin{aligned}
        C' = \frac{i}{Q_1} r^2, \quad
        C^{2'} = 0 , \quad
        C^{4'}_{\psi \phi_1 t x} = 2i Q_5 \phi_2 \sin^2 \psi \sin \phi_1. 
    \end{aligned}
\end{equation}

\paragraph{$\mathrm{T-T}$ background}

Then, the double $T$-dual is
\begin{equation}\begin{aligned}
    ds^2 = L^2\frac{dr^2}{r^2} + \frac{L^2}{r^2} dt^2 + \frac{L^2}{ r^2}dx^2 +  L^2 d \Omega_3^2 + \sqrt{\frac{Q_1}{Q_5}} \sum_{i=1}^4 dy_i^2.
\end{aligned}\end{equation}
with
\begin{equation}\begin{aligned}
e^{2 \phi} = \frac{e^{2 \phi_0}}{r^4/L^4}, \quad B=0.
\end{aligned}\end{equation}
That procedure defines a symmetric torus with each side having the same length $L_x = L_y = R$. Assuming the angles on the torus $T^2$ to be $\frac{x_i}{L}$, $R$ is defined from the metric
\begin{equation}
    \begin{aligned}
        ds^2 = r^2 \frac{dx^2}{L^2} = r^2 d \theta_x^2,
    \end{aligned}
\end{equation}
and then, $R=r$, with $\int dx = 2 \pi L$.

The T-duality determines a fixed radius $R^*$ in terms of the supergravity radius $r$. According to the Buscher rules (the supergravity description of $R \to \alpha'/R$),
\begin{equation}
\label{rst1}
    \begin{aligned}
        \frac{r_*}{L} = \frac{1}{\frac{r_*}{L}} \Rightarrow r_* = L.
    \end{aligned}
\end{equation}

\subsection{Resolved background}
\label{resolved}

The supergravity background obtained is not reliable near $r=0$, as it has a diverging dilaton. In fact, we obtained
\begin{equation}
    \begin{aligned}
        e^{2 \phi} = \frac{L^4}{r^4}e^{2 \phi_0},
    \end{aligned}
\end{equation}
with a singularity at $r = 0$. To avoid this singularity, we follow a similar manipulation performed on the Little String Theory (LST) for pure NS-NS~\cite{Giveon2017}. We introduce a bound-state string charged under $B_{2\tau x} = p(r)$ encircling the coordinate $x,\tau=it$ of $\mathrm{AdS}_3$, and promote the NS-NS fields to
\begin{equation}
\label{ds}
    \begin{aligned}
        ds^2 = \left (\frac{L^2}{r^2}\right ) p(r)(-dt^2 + dx^2) + L^2\frac{dr^2}{r^2} + \dots, \quad \mathcal{B} = p(r) d\tau \wedge dx, \\ e^{2 \phi} = e^{2 \phi_0}\frac{L^4}{r^4}p(r),
    \end{aligned}
\end{equation}
where $B$ assume a complex-valued after Wick-Rotating back to real time, $p(r)$ is a radial function that also enters in the R-R forms with components along $dt \wedge dx$, as $C_4$.

The string is also charged under the R-R p-form, and the charge of that coupling is given by 
\begin{equation}
    \begin{aligned}
        Q_1 = \int F_7 = \chi \;\Omega_3 V_{T_4},
    \end{aligned}
\end{equation}
where $\chi$ is a constant, and we assumed an ansatz for $F_7$ having components along the sphere and the torus,
\begin{equation}
    \begin{aligned}
        F_7 = \chi \; d \Omega_3 \wedge d T_4 + F_{7(2)},
    \end{aligned}
\end{equation}
where $F_{7(2)}$ is an additional term along non-compact coordinates, which is required to solve the equations of motion (see Appendix~\ref{sugra}). One find the following solution for type IIB supergravity,
\begin{equation}
    \begin{aligned}
        \chi = 2 Q_1, \quad F_3 = (1+\star_3) 2Q_5\mathrm{d Vol}(S_3) , \quad       \mathcal{C}_0 = C''_0, \quad \mathcal{C}_4 = p(r) C''_{4},
    \end{aligned}
\end{equation}
where $\star_3$ is evaluated in the subspace spanned by the deformed $\mathrm{\overline{AdS}}$ and the sphere, $\mathrm{AdS}_{3p(r)} \times S^3$, similarly to the original $\mathrm{AdS}$ background.

By requiring
\begin{equation}
    \begin{aligned}
        \lim_{r \to 0} p(r) = +r^4, \quad \lim_{r \to \infty} p(r) = +r^n, \quad n\leq4,
    \end{aligned}
\end{equation}
to keep $e^{2 \phi}$ bounded, we obtain
\begin{equation}
\label{f}
    \begin{aligned}
        p(r) = \frac{r^4}{L^4 + r^4}.
    \end{aligned}
\end{equation}
\eqref{ds} with $p(r)$ given by~\eqref{f} is a smooth spacetime assumed to extend from $(0,r_*)$.

It is important to discuss some points about the resolved background. The first point worth stressing is the contrast with the pure NS-NS model. In the pure NS-NS only a fundamental string (i.e, charged under $B_2$) is sufficient to resolve an IR divergence, while the present background cannot be solved by only turning on a non-constant $B_2$ field. Instead, the string need to be a bound-state one, charged under the R-R and NS-NS fields.

The second point worth stressing is about the flux of this bound-state string. In the way we solved it, the flux of both NS-NS and R-R part is completely fixed. However, it is also possible to find a solution where the charge under $B_2$ is free. In fact, that is straightforwardly obtained by simply promoting the field potentials and the $\mathrm{p(r)}$ function to
\begin{equation}
\label{scaling}
    \begin{aligned}
        (\mathcal{B}_2,\mathcal{C}_0,\mathcal{C}_4) \to (B_2^{\eta}, C_0^{\eta}, C_4^{\eta}) = (\eta B_2, \eta C_0, \eta C_4), \quad p(r) \to p(r)^{\eta} = \frac{r^4}{L^4+\eta^2 r^4}.
    \end{aligned}
\end{equation}
It is also straightforward to see, by looking on the equations of motion of type IIB, that~\eqref{scaling} is the only scaling possible. More precisely, we cannot scale $\mathcal{B}_2$ and $\mathcal{C}_2$ at the same time or only scale $\mathcal{C}_2$ and others R-R fields.

Remarkably, that new solution~\eqref{scaling} could either be obtained from the double T-dual $\overline{\mathrm{AdS}_3}$ by introducing a constant Kalb-Ramond field $B_{tx} = \eta$ and applying T-duality along x and t, or by applying a TsT transformation on the original $\mathrm{AdS}_3$ background (not of the double T-dual). That suggests an equivalence of stringy transformations,
\begin{equation}
    \begin{aligned}
        T_i s_{ji}^{(\eta)} T_i  = T_i T_j B T_j T_i \Big |_{|B|= |\eta|}.
    \end{aligned}
\end{equation}
We will work this equivalence in details in Section~\ref{equivalence}, but first we obtain the TsT deformation of $\mathrm{AdS}_3$ and the validity of the background in the next section.

\subsubsection*{$\mathrm{D1/D5}_{\eta}$ (TsT deformed background)}

Along the same lines above, to avoid potential problems associated with the Minkowski signature of the metric~\eqref{metric1} we first Wick-rotate $t$, $W: t \to \tau = i t$, then apply the TsT transformations over $\tau, x$, and then Wick-rotate back to $t$. We check it is a solution of type IIB supergravity on~\ref{sugra}. Using the rules of Appendix~\ref{TsT}, we discuss the R-R and NS-NS fields of the TsT-deformed background below.

\paragraph*{R-R fields}

The background has $F_1$ and $F_5$ R-R fields, besides the initial $F_3$. In terms of brane engineering, this means that we have obtained a background consisting of $D_1/D_5$ and $D_3$ branes. In any case, it is not so illustrative to analyze the details of the distribution of the branes over spacetime for reasons to become clear when we calculate the flux of the fields.

The field strength $F_1$ is
\begin{equation} \begin{aligned}
\label{F1}
F_1 = \frac{2 i \eta}{Q_1} rdr,
\end{aligned} \end{equation}
where ``$\eta$'' is the TsT parameter. A potential concern regarding the complex-valued nature of the field in this equation is addressed in the Appendix~\ref{complx}.

We also obtain a deformed $F_3$ field,
\begin{equation}\begin{aligned}
\label{F3}
F_3 = 2\left(\frac{L^4\mathrm{d Vol'(\mathrm{AdS}_3)}}{Q_1(1 +\eta^2 r^4/L^4)}+Q_5\mathrm{d Vol (S_3)}\right),
\end{aligned} \end{equation}
and an $F_5$ (also complex-valued) field,
\begin{equation} \begin{aligned}
F_5 = \frac{2i\eta r}{Q_5}dr\wedge \mathrm{d Vol (T^4)} + \
\frac{2i\eta Q_5 r^4 \sin \phi_1 \sin^2 \psi_1}{L^4+\eta^2r^4}dt\wedge dx\wedge \mathrm{d \psi \wedge d \phi_1 \wedge d \phi_2}.
\end{aligned} \end{equation}

\paragraph*{NS-NS fields}

The NS-NS fields, given by $\phi$, $H_3 = d B_2$, and the metric $g$, are also deformed. As mentioned, we now have a bound-state string coupled to $B_2$,
\begin{equation} \begin{aligned}
B_2 = \frac{i \eta r^4}{L^4 + \eta^2 r^4} dt \wedge dx.
\end{aligned} \end{equation}
together with the dilaton
\begin{equation} \begin{aligned}
e^{2\phi} = \frac{Q_1}{Q_5\left(1+\frac{\eta^2r^4}{L^4}\right)} = \frac{e^{2 \phi_0}}{1+\eta^2 r^4/L^4}.
\end{aligned} \end{equation}
For the metric, the internal part remains invariant, while the $\mathrm{AdS}_3$ part is deformed,
\begin{equation} \begin{aligned}
ds^2 = L^2\frac{dr^2}{r^2} - \frac{r^2/L^2dt^2}{1+\eta^2 r^4/L^4} + \frac{ r^2/L^2dx^2}{1+\eta^2r^4/L^4} + L^2 d \Omega_3^2 + \sqrt{\frac{Q_1}{Q_5}} \sum_{i=1}^4 dy_i^2.
\end{aligned} \end{equation}
We also need to determine whether the background remains reliable. If it breaks down in a given regime, we discard any interpretation near that limit and restrict our discussion to the regime in which the background can be trusted.

The supergravity action, to first order in $\alpha'$ and $g_s$, is
\begin{equation}\begin{aligned}
\label{classicalaction}
    S_{\mathrm{o}} = \frac{1}{2 \kappa_{10}^2} \int d^{10}x \sqrt{g} e^{-2 \phi} \left ( R + 4 ( \partial \phi)^2 - \frac{1}{2} |H_3|^2 \right),
\end{aligned}\end{equation}
where $|H_3|^2 = H_{\mu \nu \rho} H^{\mu \nu \rho}$. As we move away from the classical limit,~\eqref{classicalaction} receives corrections at order $\alpha'$ involving terms related to curvature. To be more precise, the action~\eqref{classicalaction} is obtained by pairing the equations of motion of the action with those obtained from the beta function of the sigma model describing string theory, as properly explained in~\cite{Polchinski1998}. This action, however, is valid only to first order in the perturbation. At higher orders, the beta functions $\beta_i$ receive corrections involving terms $\alpha' (R_{\mu \nu \alpha \beta} R_{\gamma}^{\nu \alpha \beta}, R^2, R_{\mu \nu \alpha \beta} R^{\mu \nu \alpha \beta})$, see~\cite{Metsaev1987} for details. These terms should therefore be included in the action,
\begin{equation}\begin{aligned}
\label{correctedaction}
    S =  S_{\mathrm{o}} + \int d^{10} x \; \alpha' (R_{\mu \nu \alpha \beta} R_{\gamma}^{\nu \alpha \beta}, R^2, R_{\mu \nu \alpha \beta} R^{\mu \nu \alpha \beta}, \dots) + O(R^3) .
\end{aligned}\end{equation}
and consequently, if the correction terms in~\eqref{correctedaction} diverge, then the perturbation theory breaks down and the classical supergravity approximation ceases to be reliable.

We consider each possible term. They are
\begin{equation}\begin{aligned}
R_{\mu\nu}R^{\mu\nu} = \frac{8L^{-4}\left(3-16\eta^2r'^4+98\eta^4r'^8-16\eta^6r'^{12}+3\eta^8r'^{16}\right)}{\left(1+\eta^2r'^4\right)^4}, \\
R = L^{-2}\frac{56\eta^2 r'^4}{\left(1+\eta^2r'^4\right)^2}, \\
R_{ab\mu\nu}R^{ab\mu\nu} = \frac{8 L^{-4} \left(3-16\eta^2r'^4+114\eta^4r'^8-16\eta^6r'^{12}+3\eta^8r'^{16}\right)}{\left(1+\eta^2r'^4\right)^4},
\end{aligned}\end{equation}
where $r'=r/L$. None of these quantities diverges at any particular radius, and all of them remain real over the entire range of $r$. Thus, the invariant quantities are smooth and not strong enough to disturb the classical description. The same is true for the tensors themselves, i.e., $R^{\mu}_{\nu \rho \sigma}, R_{\mu \nu}$, etc.

\begin{figure}[htbp]
    \centering
    \includegraphics[width=0.7\linewidth]{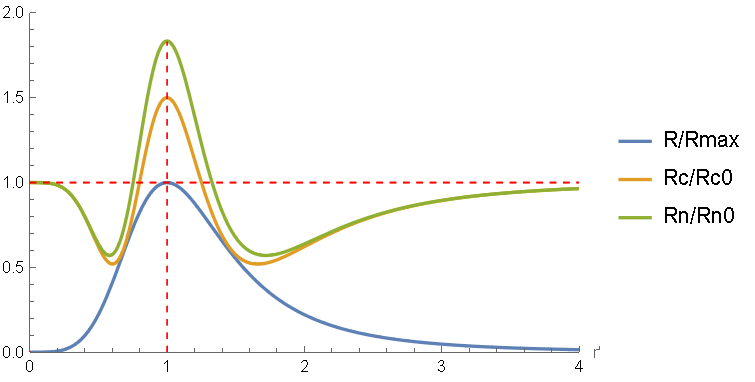}
    \caption{Plots of $\frac{R}{R_{\text{max}}}, \frac{R_{\mu \nu} R^{\mu \nu}}{R^0_{\mu \nu} R^{0 \mu \nu}}, \frac{R_{\mu \nu \rho \sigma} R^{\mu \nu \rho \sigma}}{R^0_{\mu \nu \rho \sigma} R^{0 \mu \nu \rho \sigma}}$ with respect to $\frac{r'}{\sqrt{\eta}}$.}
    \label{riemann figs}
\end{figure}

Moreover, the asymptotic limits are the same for the IR and the UV,
\begin{equation}\begin{aligned}
    \lim_{r \to 0, \infty} \; R, R_{\mu \nu} R^{\mu \nu}, R^{\alpha}_{\; \mu \nu \rho} R_{\alpha}^{\; \mu \nu \rho} \quad = \quad 0, 24L^{-4},24L^{-4}.
\end{aligned}\end{equation}
For a clearer qualitative description of the invariant quantities, we plot them with respect to the scaled radial coordinate $\frac{r'}{\sqrt{\eta}}$. The plots are given in Fig.~\ref{riemann figs}

From Fig.~\ref{riemann figs}, we can clearly see the asymptotic values are the same, but more intriguing is the fact the quantities have a maximum at $r = \frac{L}{\sqrt{\eta}}$, afterwards it decays to $0$ or $1$. That turning point will be relevant when calculating the Brown-York stress tensor coming from the boundary at that point, and is related to an $\mathbb{Z}_2$ isometry that we derive in the next section.

\subsection{Full equivalence of $\mathrm{TBT}$ and shift}
\label{equivalence}

We can understand the connection between TsT transformations and the approach followed above by analyzing how the coordinate shift is related to the introduction of a Kalb-Ramond field. This connection was identified in~\cite{Osten2016} from a different perspective, by focusing exclusively on the world-sheet description of it. More precisely, in~\cite{Osten2016} the authors noticed the $\beta$-deformation, which involves an $\mathrm{O(d,d)}$ transformation, is represented by
\begin{equation}
    \begin{aligned}
        \beta \sim \begin{pmatrix}
            1 & 0 \\
            \beta_{ij} & 1
        \end{pmatrix},
    \end{aligned}
\end{equation}
corresponding to a TsT deformation, with T applied over $x_1$ and the shifting over $x_2 \to x_2 + \beta x_1$. Another possibility was
\begin{equation}
    \begin{aligned}
        \vartheta \sim \begin{pmatrix}
            1 & \vartheta_{ij} \\
            0 & 1
        \end{pmatrix}
    \end{aligned},
\end{equation}
which also corresponds to a $\mathrm{TsT}$ transformation, but the shift is over the T-dual coordinates. This amounts to introducing a constant Kalb-Ramond field over the isometric coordinates.

Introducing a Kalb-Ramond field is more physically intuitive, and since we want to understand how TsT acts on generic solutions, we adopt this perspective on the shift, i.e., 
\begin{equation}
\label{shift}
    \begin{aligned}
        s_{ji}^{\eta} = \mathrm{T_j B T_j} \Big |_{|B| = \eta}.
    \end{aligned}
\end{equation}
However, we need to show this equivalence is true for all the fields in the supergravity level, not only the fields $(\phi,g,B)$ on the world-sheet action. 

\subsubsection*{$\mathrm{TBT}$}

We first apply a T-dual over $y$. It gives,
\begin{equation}
    \begin{aligned}
        G'_{yy} = \frac{1}{G_{yy}}, \quad G'_{\alpha y} = \frac{B_{\alpha y}}{G_{yy}}, \quad G'_{\alpha \beta} = G_{\alpha \beta} - \frac{G_{\alpha y} G_{\beta y} - B_{\alpha y} B_{\beta y}}{G_{yy}}, \\
        e^{2 \phi'} = \frac{e^{2 \phi}}{G_{yy}}, \quad
        b_0 = \sum_a B_{ay} dx^{a} + dy, \quad j = \frac{G_{\alpha y}}{G_{yy}} dx^{\alpha}, \\
        B' = B_{ij \neq y} dx^i \wedge dx^j+\frac{G_{\alpha y}}{G_{yy}} dx^{\alpha} \wedge (\sum_b B_{by} dx^{b} + dy), \\
        C'_{p} = C_{p+1[y]} + \bar{C}_{p-1} \wedge b + C_{p-1[y]} \wedge b \wedge j.
    \end{aligned}
\end{equation}
where $\bar{K}$ is $\bar{K} = K - K_{[y]} \wedge dy$ and $j$ and $b_0$ are auxiliary currents, as defined in~\cite{Imeroni2008}. We then perform another T-duality along $y$ and introduce a constant $B$-field. From the supergravity point of view, this can always be done, as the field $B$ enters in the IIB equations of motion (Appendix~\ref{sugra}) only via $H = d(B + b) = dB$, which remains zero. This has topological effects because it generates a flux through a cycle, but we postpone that discussion until later.
\begin{equation}
    \begin{aligned}
        B'' = \bar{B}' + b dx \wedge dy.
    \end{aligned}
\end{equation}
Finally, applying another T-duality over $y$
\begin{equation}
\label{g1}
    \begin{aligned}
        G''_{yy} = G_{yy}, \\
        (\alpha\neq x,y) \;G''_{\alpha y} = \frac{B''_{\alpha y}}{G'_{yy}} = \frac{G_{\alpha y}}{G_{yy} G'_{yy}} = G_{\alpha y}, \\ G''_{xy} =\frac{B''_{xy}}{G'_{yy}} = \frac{\frac{G_{xy}}{G_{yy}} + b}{G'_{yy}} = G_{xy} + b G_{yy}, \\
        (i,j \neq x,y) \;G''_{ij}  = G_{ij} - \frac{G_{iy} G_{jy} - B_{iy} B_{jy}}{G_{yy}} - G_{yy}( \frac{B_{iy} B_{jy}}{G_{yy}^2} - \frac{G_{iy} G_{jy}}{G_{yy}^2 }) = G_{ij}, \\
        G''_{xx} = G_{xx} - \frac{G_{xy}^2 - B_{xy}^2}{G_{yy}} - \frac{B_{xy}^2/G_{yy}^2 - (G_{xy}/G_{yy} + b)^2}{G'_{yy}} = G_{xx} + 2 b G_{xy} + b^2 G_{yy}, \\
        (j \neq x,y) \;G''_{xj} = G_{xj} - \frac{G_{xy} G_{jy} - B_{xy} B_{jy}}{G_{yy}} - G_{yy}( \frac{B_{xy}}{G_{yy}}\frac{B_{jy}}{G_{yy}} - (b + \frac{G_{xy}}{G_{yy}}) \frac{G_{jy}}{G_{yy}})) \\
        = G_{xj} + b G_{jy}.
    \end{aligned}
\end{equation}
We now check the other NS-NS fields. The dilaton transformation is straightforward,
\begin{equation}
    \begin{aligned}
        e^{2\phi''} = \frac{e^{2\phi'}}{G_{yy'}} =  e^{2\phi}.
    \end{aligned}
\end{equation}
For the Kalb-Ramond field, we impose the condition that $b=0$ should give the initial field back. We then have
\begin{equation}
    \begin{aligned}
        B''' = \bar{B}'' + j' \wedge b' = B + f(b),
    \end{aligned}
\end{equation}
with $f(0) = 0$ and
\begin{equation}
    \begin{aligned}
        j' = \sum_{\alpha \neq y}\frac{G'_{\alpha y}}{G'_{yy}} dx^{\alpha} = \sum_{\alpha} B_{\alpha y} dx^{\alpha}.
    \end{aligned}
\end{equation}
Then,
\begin{equation}
    \begin{aligned}
        f(b) = b \;j' \wedge dx =  b B_{ay} dx^a \wedge dx.
    \end{aligned}
\end{equation}
Regarding the R-R fields, we had after the first T-dual
\begin{equation}
    \begin{aligned}
        C'_p = C_{p+1[y]} + \bar{C}_{ p-1} \wedge b_0 + C_{p-1[y]} \wedge b_0 \wedge j .
    \end{aligned}
\end{equation}
And then, the second,
\begin{equation}
    \begin{aligned}
        C''_p = C'_{p+1[y]} + \bar{C}'_{ p-1} \wedge b' + C'_{p-1[y]} \wedge b' \wedge j'  = C_p + g(b),
    \end{aligned}
\end{equation}
where $g(b)$ follows the same logic as before, i.e., $g(0) = 0$. The part containing $b$ comes from $B_{xy}$, so
\begin{equation}
    \begin{aligned}
        g(b) = b\;\bar{C}'_{ p-1} \wedge dx + b \;C'_{p-1[y]} \wedge dx \wedge j' = b ( \bar{C}_{p-1}' - C'_{p-1[y]} \wedge j') \wedge dx =\\
        b( C_{p-1}' - C_{p-1[y]}' \wedge dy - C'_{p-1[y]} \wedge j') \wedge dx,
    \end{aligned}
\end{equation}
where the primed R-R fields are expressed in terms of the undeformed fields,
\begin{equation}
    \begin{aligned}
        C'_{p-1[y]} = \bar{C}_{p-2}  - \sum_{\alpha} \frac{G_{\alpha y}}{G_{yy}} C_{p-2[y]} \wedge dx^{\alpha}, \\
        C'_{p-1} = C_{p[y]} + \bar{C}_{p-2} \wedge (B_{\alpha y} dx^{\alpha} + dy) + C_{p-2[y]} \wedge ( B_{by} dx^b + dy) \wedge \frac{G_{ay}}{G_{yy}} dx^a.
    \end{aligned}
\end{equation}
For convenience, define $b_3 = \sum_{\alpha} B_{\alpha y} dx^{\alpha} + dy,\; q = \sum_b \frac{G_{by}}{G_{yy}} dx^b$. Then, the above reduces to
\begin{equation}
    \begin{aligned}
        g(b)=b\left( C_{p[y]} +\bar C_{p-2}\wedge b_3 +C_{p-2[y]}\wedge b_3 \wedge q-\bar C_{p-2}\wedge b_3 +C_{p-2[y]}\wedge q\wedge b_3 \right) \wedge dx.
    \end{aligned}
\end{equation}
The second term cancels with the fourth, while the third cancels with the last one by using $q \wedge \eta = - \eta \wedge q$ for 1-forms. We finally get
\begin{equation}
    \begin{aligned}
        g(b) = b \; C_{p[y]} dx.
    \end{aligned}
\end{equation}
Therefore, the final R-R fields are
\begin{equation}
\label{cp3}
    \begin{aligned}
        C_p'' = C_p + b \;C_{p[y]} \wedge dx.
    \end{aligned}
\end{equation}

\subsubsection*{Shift}
We can now compare that transformed background with the one obtained by shifting a coordinate $x_2 \to x_2 +\eta x_1$. For that, assume the line element
\begin{equation}
    \begin{aligned}
        ds^2 = G_{\alpha \beta} dx^{\alpha} dx^{\beta} + 2G_{y \alpha} dx^{\alpha} dy + G_{yy} dy^2 + 2G_{yx} dy dx + G_{xx} dx^2 + 2 G_{x \alpha} dx dx^{\alpha}.
    \end{aligned}
\end{equation}
Now, shifting $y \to y + \eta x$ we obtain
\begin{equation}
\label{g2}
    \begin{aligned}
        G'_{\alpha \beta} = G_{\alpha \beta}, \quad G'_{\alpha y} = G_{\alpha y}, \quad G'_{yy} = G_{yy}, \quad G'_{xy} = G_{xy} + \eta G_{yy}, \\
        G'_{x \beta} = G_{x \beta} +\eta G_{y \beta}, \quad G'_{xx} = G_{xx} + 2  G_{xy} \eta + \eta^2 G_{yy}.
    \end{aligned}
\end{equation}
Comparing~\eqref{g1} with~\eqref{g2}, we see that the transformed metric under ``$\mathrm{TBT}$'' and the one shifted are the same, if $\eta = B$. 

The other NS-NS fields are simpler to treat. $\Phi$ is unchanged when shifting, but $B$ goes to
\begin{equation}
    \begin{aligned}
        B = B_{iy} dx^i \wedge dy + B_{ij} dx^i \wedge dx^j \to B+ \eta B_{iy} dx^i \wedge dx,
    \end{aligned}
\end{equation}
as the one obtained from the transformations.

Finally, we check the R-R fields. We consider $C_p$, and write it in the following useful form
\begin{equation}
\label{cp}
    \begin{aligned}
        C_p = C_{i_1 \dots i_p} dx^{i_1} \wedge \dots \wedge dx^{i_p} + C_{i_1 \dots i_{p-1} y} dx^{i_1} \wedge \dots \wedge dx^{i_{p-1}} \wedge dy \\
        + C_{i_1 \dots x y} dx^{i_1} \wedge \dots \wedge dx^{i_{p-2}} \wedge dx \wedge dy.
    \end{aligned}
\end{equation}
Then, shifting~\eqref{cp} $y \to \eta x$ only affects the middle component, as the first is independent of $y$ and this gives a contribution proportional to $dx \wedge dx$, which vanishes. Thus
\begin{equation}
\label{cp2}
    \begin{aligned}
        C_p \to C_p + \eta \;C_{i_1 \dots i_{p-1} y} dx^{i_1} \wedge \dots \wedge dx^{i_{p-1}} \wedge dx  = C_p + \eta C_{p[y]} \wedge dx.
    \end{aligned}
\end{equation}
Finally, comparing~\eqref{cp2} with~\eqref{cp3}, we see all fields match when $\eta = B$. Then, in fact, shifting the coordinates is equivalent to introducing a constant Kalb-Ramond field in the dual coordinates, and therefore
\begin{equation}
\label{e1}
    \begin{aligned}
        T_i s_{ji}^{(\eta)} T_i  = T_i T_j B T_j T_i \Big |_{|B|= |\eta|}.
    \end{aligned}
\end{equation}
\eqref{e1} is true, however, when both sides are not diverging. That will be relevant for the discussion of the pure NS-NS in Section~\ref{NS-NS}, where we will clearly see the difference of the backgrounds response to the TsT deformation.

\subsection*{The $\mathbb{Z}_2$ symmetry of the metric}

The fixed radius obtained from the T-duality differs from the one that is fixed under the $\mathbb{Z}_2$ isometry of the metric by a scaling of $\eta$,
\begin{equation}
\label{eaeae}
    \begin{aligned}
        r \to \frac{L^2}{r \eta}.
    \end{aligned}
\end{equation}
But we could also assume that $\eta$ acts as a topological effect. In fact, that is further supported by the fact $\eta$ can be completely absorbed by a scaling of the coordinates of the background,
\begin{equation}
    \begin{aligned}
        r \to \frac{r}{\sqrt{\eta}}, \quad x,t \to \sqrt{\eta}\; x,t.
    \end{aligned}
\end{equation}
Then, all the fields, including the metric, are independent of the $\eta$ parameter. The new $\mathbb{Z}_2$, in that case, is simple
\begin{equation}
    \begin{aligned}
        r \to \frac{L^2}{r},
    \end{aligned}
\end{equation}
giving $r_* = L$ from~\eqref{rst1}. The periodicity length of the compact torus $U(1)_x \times U(1)_t$ is modified, however, to
\begin{equation}
    \begin{aligned}
        \int dx = T \to \int dx' = \frac{T}{\sqrt{\eta}}.
    \end{aligned}
\end{equation}
We find that topological prescription more appropriate to calculations, although the background with $\eta$ explicit is more physically intuitive.

It is important to clarify a potential misconception of the $\mathbb{Z}_2$ above. The isometry does not imply the fields in the supergravity background should be invariant under it\footnote{although the observables we calculated, such as the open string coupling and the rank of the gauge group, are $r$ independent and automatically invariant under it}. Instead, assuming the topological perspective, the $\mathbb{Z}_2$ works heuristically as a strong/weak duality on the supergravity fields, but with the fields norm bounded. In fact, the coupling constant is 
\begin{equation}
    \begin{aligned}
        g_s = \frac{g_s^{(0)}}{\sqrt{1+ r^4/L^4}} \in [g_s^{(0)},0],
    \end{aligned}
\end{equation}
where $g_s \to 0$ at large radius and $g_s^{(0)}$ at small radius, with the bounds saturated by the IR and UV.

Under $\mathbb{Z}_2$, $g_s$ transforms to
\begin{equation}
    \begin{aligned}
        g_s^{2Z_2} = \frac{g_s^{2(0)}}{1+ r^4/L^4}  r^4/L^4 = g_s^{2(0)} -g_s^2 \in [0,g_s^{(0)}],
    \end{aligned}
\end{equation}
while the NS-NS $B_2$ field transforms to
\begin{equation}
\label{b2z}
    \begin{aligned}
        B_2^{\mathbb{Z}_2} = \frac{i L^4}{L^4+ r^4} = i - B_2.
    \end{aligned}
\end{equation}
The transformed Kalb-Ramond field results from a twist followed by a gauge transformation. The twisting comes from a singularity at $r_*$ present in the metric if one does not perform any Wick rotation. We explore that twisting in the next section, making connection of the UV of the model with the Alday-Maldacena prescription~\cite{Alday2007}.

\section{Beyond the fundamental domain}
\label{beyond the t}

To compare the double T-dual with the UV of the $\mathrm{AdS}_{3\eta}$, we explicitly analyze each field and check if the final truncation consistently gives a supergravity solution.

\paragraph*{R-R fields}

The $F_1$ field is left unchanged,
\begin{equation} \begin{aligned}
\label{f11}
F_1 = 2i \frac{r}{Q_1} dr.
\end{aligned} \end{equation}
The $F_3$ field is self-dual, but its component along $r$ vanishes at large radius. Then, to preserve self-duality, $F_3$ vanishes,
\begin{equation}\begin{aligned}
\label{f31}
    F_3 = 0.
\end{aligned}\end{equation}
For the $F_5$ field, we retain the leading term in each component,
\begin{equation} \begin{aligned}
\label{F51}
F_5 = 2i\left(\frac{r}{Q_5}dr\wedge \mathrm{d Vol (T^4)}+ Q_5 dt\wedge dx\wedge \mathrm{d Vol (S_3)}\right).
\end{aligned} \end{equation}
Comparing~\eqref{f11},~\eqref{f31},~\eqref{F51} with the field strength obtained from~\eqref{c1c2c3}, we see that they agree. 

\paragraph*{NS-NS fields}

For the NS-NS fields, the dilaton goes to
\begin{equation} \begin{aligned}
\label{phi1}
g_s^2 = e^{2\phi} = \frac{e^{2\phi_0}}{r^4/L^4},
\end{aligned} \end{equation}
which means that $g_s \to 0$ is quite small in the UV, as expected. Also, $B$ asymptotics to $i$, the large gauge factor we obtained after applying $\mathbb{Z}_2$ on it.

The metric is again $\mathrm{AdS}_3$, with the $t,x$ part being $\frac{1}{Q_1^2 Q_5^2 r^2} \left(-dt^2 + dx^2 \right)$. In the way we wrote it, i.e., with the R-R fields~\eqref{F1},~\eqref{f31},~\eqref{F51}, the dilaton field~\eqref{phi1}, and the metric, we verify explicitly in Appendix~\ref{UVT} that this configuration satisfies type IIB supergravity equations.

Following Maldacena and Russo, we could call that solution an instanton~\cite{Maldacena1999}. The reason to call it that way, as explained in their paper, is that the solution has an asymptotic string coupling going to zero, $g_s \to 0$. The vanishing of $g_s$ means a freezing of quantum oscillations and suppression of interactions as we approach the boundary, a behavior characteristic of instanton solutions.

\paragraph*{Supersymmetry}

An important property of the UV solution is that it preserves $1/4$ of the total supersymmetry of $d=10$ supergravity, or in other words, the amount of supersymmetry is the same for the undeformed case, $\eta=0$. Then, both IR and UV share the same number of Killing spinors. Here we follow the appendix of~\cite{Nunez2023} for conventions, but we discuss the spinor solution explicitly in our Appendix~\ref{SUSY}.

To check that susy is preserved, we need to solve $\delta \lambda = \delta \psi_{\mu} = 0$. For the UV solution, it simplifies to
\begin{equation}\begin{aligned}
\label{dilatino}
\delta\lambda = \left(\Gamma^\mu\partial_\mu\Phi - e^\Phi F_\mu\Gamma^\mu(i\sigma_2)\right)\epsilon
\end{aligned}\end{equation}
and
{\small
\begin{equation}\begin{aligned}
\label{gravitino}
\delta\Psi_\mu = \partial_\mu\epsilon + \frac{1}{4}\omega^{ab}_\mu\Gamma_{ab}\epsilon + \frac{e^\Phi}{8}\left(F_\nu\Gamma^\nu(i\sigma_2) + \frac{1}{2\cdot5!}F_{\nu\lambda\rho\sigma\tau}\Gamma^{\nu\lambda\rho\sigma\tau}(i\sigma_2)\right)\Gamma_\mu\epsilon.
\end{aligned}\end{equation}}
While the explicit solutions for the spinors are on appendix, here we reproduce the usual integrability analysis used to determine whether there exists a nonzero $\epsilon$ satisfying the equations~\cite{Nunez2023}. The dilatino variation can be written as
\begin{equation}\begin{aligned}
    \delta \lambda = M \epsilon,
\end{aligned}\end{equation}
where $M$ is a $2\times 2$ block-matrix. Then, there exists $\epsilon \neq 0$ if $\det M = 0$. $M$ is
\begin{equation}\begin{aligned}
\label{Minitial}
    M = \Gamma^\mu\partial_\mu\Phi - e^\Phi F_\mu\Gamma^\mu(i\sigma_2) = \begin{pmatrix}
        \Gamma^\mu\partial_\mu\Phi & -e^\Phi F_\mu\Gamma^\mu \\
        e^\Phi F_\mu\Gamma^\mu & \Gamma^\mu\partial_\mu\Phi
    \end{pmatrix}.
\end{aligned}\end{equation}
Since $\Phi$ is a function of $r$, and $F_{\mu} = F_{\mu} \delta^{\mu}_r$, the components of $M$ contain the $\Gamma^r$ matrix, and therefore each of the components commute. Consequently, the determinant of $M$ is $\det M =  \det(\Gamma^r\partial_r\Phi  \Gamma^r\partial_r\Phi +  e^{2\Phi} F_r\Gamma^r F_r\Gamma^r)$. Substituting the expressions for the fields, we obtain
\begin{equation}\begin{aligned}
    \det(M) \propto 4 Q_1 Q_5 - 4 Q_1 Q_5 = 0.
\end{aligned}\end{equation}
We also need to check the gravitino equation. Although it is more involved, its variation can be written as
\begin{equation}\begin{aligned}
\label{gravitin1}
    \delta \psi_{\mu} = \partial_{\mu} \epsilon + M_{\mu} \epsilon = (\partial_{\mu} + M_{\mu}) \epsilon = (d+M)\epsilon = 0.
\end{aligned}\end{equation}
Then, $M_{\mu}$ acts as a connection. To solve for $M_{\mu}$ independently of $\epsilon$, we can apply the exterior derivative and the connection on~\eqref{gravitin1} to obtain
\begin{equation}\begin{aligned}
\label{45eq}
    \left (dM + M \wedge M \right) \epsilon = 0.
\end{aligned}\end{equation}
Then, calling the curvature $W = d M + M \wedge M$, the above is equivalent to $W \epsilon = 0$. Again, as we expect a solution for $\epsilon \neq 0$, we need that $\det W = 0$.

Out of the $45$ equations in~\eqref{45eq}, only $8$ spinors satisfy all of them. After imposing Majorana conditions, only $4$ degree of freedom was left. The details of the structure of the spinors are in Appendix~\ref{SUSY}. Thus, the deformation preserves the supersymmetry of the undeformed background.

\subsubsection*{Neumann-Dirichlet charges}

The Neumann and the Dirichlet boundary conditions on an open string are connected with the conserved world-sheet charges in a similar way described in~\cite{Seiberg_1999}. The world-sheet sigma model action is
\begin{equation}
    \begin{aligned}
        S = \frac{1}{2 \pi \alpha'} \int d^2 \sigma ( \sqrt{h} h^{ab} \partial_a X^{\mu} \partial_b X^{\nu} g_{\mu \nu} + i \epsilon^{ab} B_{\mu \nu} \partial_a X^{\mu} \partial_b X^{\nu} ).
    \end{aligned}
\end{equation}
The world-sheet momentum is a conserved charge density in the world-sheet time $\tau$. Assuming a diagonal spacetime metric, and calling $t=y$ to avoid confusion with $\tau$, the momentum density is given by
\begin{equation}
    \begin{aligned}
        \mathcal{P}_y = g_{yy} \dot{y} + iB_{yx} x'.
    \end{aligned}
\end{equation}
As $B$ is complex, the momentum is real. The asymptotic value of $\mathcal{P}_{y,x}$ are
\begin{equation}
    \begin{aligned}
        \mathcal{P}_y =\begin{cases}
            \lim_{r \to 0}, \qquad -\frac{r^2}{L^2} \dot{y} - \frac{r^4}{L^4} x', \\
            \lim_{r \to \infty}, \qquad -\frac{L^2}{r^2} \dot{y} - x'          
        \end{cases}, \qquad  P_x =\begin{cases}
            \lim_{r \to 0}, \qquad \frac{r^2}{L^2} \dot{x} +\frac{r^4}{L^4} y', \\
            \lim_{r \to \infty}, \qquad \frac{L^2}{ r^2} \dot{x} +  y'       
        \end{cases}.
    \end{aligned}
\end{equation}
The conserved charge can be obtained by integrating over the world-sheet space coordinate $\sigma$, $p_i = \int d\sigma P_i$.

Calling the winding $\omega_i = \int d \sigma x^{i'} = \Delta x^i$, and keeping the dominant term in above, we obtain the following relation between the charges at IR and UV,
\begin{equation}
    \begin{aligned}
        p_{y(r \to r_0)} = \int d \sigma\; \frac{r^2}{L^2} \dot{y} = p_{y (r \to \infty)}= \Delta x, \\
        p_{x (r \to r_0)}= \int d \sigma \;\frac{r^2}{L^2} \dot{x} = p_{x(r \to \infty)} =-\Delta y,
    \end{aligned}
\end{equation}
where $r_0$ is a small radius working as an IR cutoff.

This is precisely the relation obtained by T-dualizing the spacetime with a string keeping a fixed momentum at a IR branes. A similar calculation has been performed in the Witten and Seiberg paper~\cite{Seiberg_1999}, where the authors studied how the presence of $B$ fields modifies the dynamics of the Yang-Mills and the string embedded on it. They also realized that $B \to 0$ means Neumann conditions, while $B \to \infty$ (or $g \to 0$) gives Dirichlet conditions. As these limits are equivalently described by the radius $r$, it is the same as saying $r \to 0$ the string satisfies Neumann conditions, and Dirichlet in the opposite limit.

The momentum $p_{x,y}$ being mapped to the winding of the coordinates $\omega_{y,x}$ dynamically suggests a twisting between the $\mathrm{AdS}$ coordinates. While this is not necessarily a problem when $t$ is complex, as $x_{1,2}$ are treated on equal footing, we can find out why that happens by analyzing the TsT deformation of $\mathrm{AdS}_3$ without any Wick-rotating. The metric has a physical singularity at $r = \frac{L}{\eta^{1/2}}$, 
\begin{equation}
    \begin{aligned}
        ds^2 = \frac{\frac{r^2}{L^2}}{1-\eta^2 \frac{r^4}{L^4}} (dx^2 - dt^2),
    \end{aligned}
\end{equation}
Before the radial singularity the signature was $(-1,1)$, but for radius larger than $r_*$ the signature becomes $(1,-1)$, with the time coordinate acting like a spatial coordinate and vice versa. Following that line of reasoning, the singularity prevents this from happening. More precisely, by performing two Wick rotations we remove the singularity from all the physical quantities, as discussed in Section~\ref{resolved}, and we are able to ``access'' a region beyond the energy scale at which the Lorentzian theory would breaks down, $r \sim \frac{L}{\sqrt{\eta}}$ (or $r \sim L$). Yet, the information about the singularity is not completely lost, but is manifested as a special point in spacetime. In fact, the twisting information is not lost, but physically manifested by the interchange of Dirichlet conditions on $x$ and Neumann conditions on $y$ on open strings.

\section{Pure NS-NS contrast}
\label{NS-NS}

As we mentioned, a pure NS-NS background is completely described by a non-linear sigma model/world-sheet action, and dual to marginal currents deformations on the sigma action~\cite{Giveon2017}, as we can embed a bosonic string sweeping the spacetime with a Polyakov action fully containing the entire supergravity field content, in clear contrast with the R-R supported solution.

The double T-duality perspective of the TsT proposed above can be one possible approach to the question of why pure NS-NS and R-R supported $\mathrm{AdS}$, backgrounds related by an S-duality, behave differently under TsT. 

The pure NS-NS supergravity background is equal to the undeformed R-R $\mathrm{AdS}_3$, but with a non-vanishing $H_3$ field given by
\begin{equation}
    \begin{aligned}
        H_3^{NS} = e^{\phi} F_3,
    \end{aligned}
\end{equation}
$F_3^{NS} = 0$ and $\phi \to -\phi$. Now, to obtain the TsT from our equivalence we should first perform two T-dualities, over $t$ and $x$. We obtain first
\begin{equation}
    \begin{aligned}
        g'_{tt} = \frac{1}{g_{tt}}, \quad g'_{tx} = \frac{B_{xt}}{g_{tt}}, \quad g'_{xx} = g_{xx} + \frac{B_{tx}^2}{g_{tt}}, \quad e^{2 \phi' } = \frac{e^{2\phi}}{g_{tt}}, \quad B' = B_{[t]}.
    \end{aligned}
\end{equation}
Now, performing a T-duality over $x$ gives
\begin{equation}
    \begin{aligned}
        g''_{xx} = \frac{1}{g'_{xx}} = \frac{g_{tt}}{g_{xx} g_{tt} + B_{tx}^2}, \quad g'_{tx} = 0, \quad g''_{tt} = \frac{g_{xx}}{g_{tt} g_{xx} + B_{tx}^2}, \\
        e^{2\phi''} = \frac{e^{2 \phi'}}{g_{xx}'} = \frac{e^{2 \phi}}{g_{tt} g_{xx} + B_{tx}^2}, \quad
        B'' = \frac{g'_{tx}}{g'_{xx}} dt \wedge dx = \frac{B_{tx}}{g_{tt} g_{xx} + B_{tx}^2} dt \wedge dx.
    \end{aligned}
\end{equation}
We see that all the NS-NS fields, including individual components of it, has the same conformal factor, $\frac{1}{g_{tt} g_{xx} + B_{tx}^2}$. That factor  vanishes for all radius $r$. In fact,
\begin{equation}
\label{gtx}
    \begin{aligned}
        g_{tt} g_{xx} + B_{tx}^2 = (-r^2/L^2)(r^2/L^2) + \left(L^{-2} r^2 \right)^2 =0.
    \end{aligned}
\end{equation}
The vanishing of~\eqref{gtx} is not accidental, but unavoidable, since Wick rotating $g_{tt}$ would give a positive $g_{tt} g_{xx}$ factor but $B_{tx}^2 \to (i B_{tx})^2$ would be negative, with the expression vanishing. Then, it is an inherent property of that supergravity background. 

That also has been noticed in~\cite{OColgain2012}, although not in the context of $\mathrm{TsT}$. In fact, we could have obtained the same conclusion by analyzing the $E = G+ B$ object,
\begin{equation}
    \begin{aligned}
        E_{tx} = G + B = \begin{pmatrix}
            -\frac{r^2}{L^2} & - \frac{r^2}{L^2} \\
            \frac{r^2}{L^2} & \frac{r^2}{L^2}
        \end{pmatrix} = \frac{r^2}{L^2} \begin{pmatrix}
            -1 & -1 \\
            1 & 1
        \end{pmatrix},
    \end{aligned}
\end{equation}
which is not invertible, $\det E = 0$. 

This does not mean we cannot perform a TsT transformation over pure NS-NS $\mathrm{AdS}_3$. Rather, it means that the perspective described in~\eqref{e1} is not applicable here. Since the motivation for a connection between cutoff and the TsT deformation relies on the equivalence between the these string operations, that imply the deformed $\mathrm{AdS}_{3 \;\text{NS-NS}}$ solution does not have a fundamental domain and a natural cutoff, which is expected, since the dual holographic operator is fully described by the single-trace variant of $\mathrm{T\bar{T}}$,~\cite{Giveon2017}.

\section{Holographic perspective of radial cutoff $r_*$}
\label{holograpp}

\subsection{Discussion}

As we have seen, applying $n$ T-dualities along the R-R supported $\mathrm{AdS}_{n+1}$ directions generates another $\overline{\mathrm{AdS}}$ geometry. In particular, a double T-duality along the $x$ and $t$ directions of $\mathrm{AdS}_3$ generates part of the geometry known as the bosonic superconformal $\overline{\mathrm{AdS}}$, studied by Alday and Maldacena in~\cite{Alday2007}. For practical purposes, such as the study of scattering amplitudes of massless $\mathrm{SU}(N)$ gauge fields (gluons), these T-dualities along the $\mathrm{AdS}$ directions are sufficient. The reason is that the holographic prescription proposed identifies the scattering amplitude with the exponential of the on-shell action of a probe string subject to fixed momentum boundary conditions (mapped into Dirichlet boundary in the dual superconformal), and therefore the rest of the fields are not relevant. 

There is an important assumption underlying that holographic proposal. It is assumed that the observables of $\mathcal{N}=4$ SYM, as described by the standard $\mathrm{AdS}_5$ holographic prescription, can be computed equivalently using either the original $\mathrm{AdS}$ background or its bosonic dual superconformal. This equivalence is verified when one considers the complete dual superconformal background, obtained by performing additional bosonic T-dualities on internal coordinates, followed by fermionic T-dualities~\cite{Berkovits2008}.

In the present case, we have only established a relation between the UV region of the deformed $\mathrm{AdS}_{3\eta}$ geometry and the bosonic dual superconformal of Alday and Maldacena. We therefore cannot directly invoke the self-duality argument described above. Nevertheless, we still expect that some sort of dual holographic description may exist, since observables calculated in the IR could be mapped to observables on the UV. One indication in that direction comes from the $\mathbb{Z}_2$ isometry, which exchanges the boundary and the horizon while leaving the metric invariant. Consequently, the two regions are geometrically indistinguishable, and the metric alone does not provide a criterion for identifying one as the boundary and the other as the horizon. Moreover, because of the $\mathbb{Z}_2$, the corresponding dynamical equations, including those governing brane embeddings and scalar and fermionic fields, always generates two dual solutions of the equations of motion. Every solution in the region $r<r_*$ has a corresponding solution in the region $r>r_*$, related to the former by the $\mathbb{Z}_2$ transformation. In this sense, the same bulk dynamics admits two complementary descriptions, one associated with each side of $r=r_*$. 

Then, according to our initial motivation, we assume a timelike hypersurface located at the radial position $r=r_*$, and study the implications of that proposal. Based on the calculations below and the~\cite{McGough2016} proposal, we interpret that as the boundary has been moved to $r=r_*$,
\begin{equation}
\label{rc}
    \begin{aligned}
        r_c = L.
    \end{aligned}
\end{equation}

\subsection{Brown-York tensor}
\label{brown}

Since we are introducing a cutoff at $r = r_c$, the normal vector to that surface is
\begin{equation}
    \begin{aligned}
        \hat{n} = n^r \hat{e}_r = \frac{r}{L} \hat{r}, \quad |\hat{n}| = n^i n^j g_{ij} = r^2 \frac{1}{r^2} = 1,
    \end{aligned}
\end{equation}
as the orthonormal vector is parallel to the radial direction. The extrinsic curvature is given by
\begin{equation}
\label{kijs}
    \begin{aligned}
        K_{ij} = -\nabla_i n_j.
    \end{aligned}
\end{equation}
For the metric $ds^2 = g_{rr} dr^2 + \gamma_{ij}(r) (-dt^2 +dx^2 + \dots)$,~\eqref{kijs} could also be written as $K_{ij} = \frac{1}{2 g_{rr}} \partial_r \gamma_{ij}$, since we are assuming it to be independent of the internal coordinates. Unless otherwise stated, we will integrate over the internal components in the subsequent calculations.

Therefore, the extrinsic curvature components are
\begin{equation}
    \begin{aligned}
        K_{ij}= \frac{L}{r}\frac{r^2}{2L^4} \partial_r \frac{r^2}{1+r^4/L^4}\delta_{ij}, \quad        K_{ir} = - \Gamma^r_{ir} n_r = 0, \quad        K_{rr} = \partial_r \frac{L}{r} + \frac{ \partial_r \log r/L}{r/L} = 0.
    \end{aligned}
\end{equation}
Thus, the trace $K$ is
\begin{equation}
    \begin{aligned}
        K = \frac{2}{L} \frac{L^4 - r^4}{L^4+ r^4}.
    \end{aligned}
\end{equation}
At $r=L$ not only the trace vanishes, but every component. That happens as a consequence of the $\mathbb{Z}_2$ isometry, as we have inserted the cutoff above the fixed point of that discrete symmetry.

That means the geodesics over the surface embedded at that position are also the geodesics of the spacetime without the surface. For example, a flat plane $H_2$ within the Euclidean metric $E_2$ has a vanishing extrinsic curvature. 

To obtain the Brown-York stress tensor, we need to add a Gibbons-Hawking boundary term to the action
\begin{equation}
\label{S}
    \begin{aligned}
        S = S_0 + \frac{1}{8 \pi G}  \int_{\partial M} d^{d-1}x \sqrt{h} K e^{-2\phi}.
    \end{aligned}
\end{equation}
It is worth stressing that the Brown-York overall factor is different from $S_0$, $\frac{1}{16 \pi G}$, and that will be important for the ASG calculations.

Varying~\eqref{S} with respect to the induced metric, the part $\sqrt{h} K$ gives the usual for the Brown-York (BY) stress tensor, and the dilaton gives an additional term. The BY tensor is given by
\begin{equation}
\label{tijb}
    \begin{aligned}
        e^{2\phi} T_{ij} = \frac{1}{8 \pi G} \left ( K \gamma_{ij}-K_{ij}  +2 \gamma_{ij} \hat{n}^{\mu} \partial_{\mu} \phi\right).
    \end{aligned}
\end{equation}
See~\cite{Bhattacharya2023} for a derivation of $T_{ij}$ in Jordan-Frame. There, they assumed the scalar $F(\phi) = \phi$, while here we have $F(\phi) = e^{-2\phi}$, and for that reason we have an additional factor of $2$. The dynamical part of the dilaton contribution to the stress tensor, $j_{\mu} = \partial_{\mu} \phi$, can be interpreted as a current flow. In Section~\ref{bounds}, we derive the asymptotic boundary conditions for the action with the Gibbons-Hawking correction, with that current being smooth over the surface.

\subsection{Integrability and non-locality}
\label{int and non-l}

The TsT deformations are integrable at the world-sheet level. Indeed, if we call $E = g + B$, then
\begin{equation}\begin{aligned}
E_0^{-1} + \Omega = E^{-1},
\end{aligned}\end{equation}
where $\Omega$ is a matrix deformation parameter defined as
\begin{equation}
    \begin{aligned}
        \Omega^{mn} = - 2  r^{ij} v_i^m v_j^n,
    \end{aligned}
\end{equation}
where $v^i$ are Killing vectors of the metric with $m$ components, and $r^{ij}$ is an antisymmetric matrix. For the TsT, $r^{ij}$ is
\begin{equation}\begin{aligned}
r^{ij} = \frac{1}{2}  \partial_t \wedge \partial_x,
\end{aligned}\end{equation}
and, since it is constant, it is a solution not only of type II supergravity but also of the classical Yang-Baxter equations,
\begin{equation}
\label{rij}
    \begin{aligned}
         \relax [RX,RY] - R[X,RY] - R[RX,Y] =0\leftrightarrow [r_{12}, r_{13}] + [r_{13}, r_{23}] + [r_{12}, r_{23}] = 0. 
    \end{aligned}
\end{equation}
In other words, if $r_{ij}$ from a specific deformation satisfies~\eqref{rij}, it is classically integrable of Yang-Baxter type~\cite{Araujo2018}. For the constant $r$ matrix we have obtained,~\eqref{rij} is satisfied.

One further aspect of a non-vanishing Kalb-Ramond field is to promote the interaction of operators in an open-string theory to be non commutative, as proposed and explained in~\cite{Seiberg_1999} and~\cite{Lunin2005}, by the following way
\begin{equation}
\label{fg}
    \begin{aligned}
        f \cdot g \to f \star g= f \cdot g+ \frac{i}{2} \theta^{mn} \partial_m f \partial_n g + O(\theta^2),
    \end{aligned}
\end{equation}
where $\cdot$ is the commuting operator, $\star$ is the Moyal star product, and $\theta$ is an antisymmetric factor to be defined in the next line.

The non-commutativity algebra of Yang-Mills can also be seen from the Seiberg-Witten limit, $\alpha' \to 0$. In that case, $\theta$ is
\begin{equation}
    \begin{aligned}
        \theta^{ij} = 2 \pi \alpha' \left ( \frac{1}{g+2\pi \alpha' B} \right)^{ij} \underbrace{\to}_{\alpha' \to 0} B^{-1}_{ij}.
    \end{aligned}
\end{equation}
That sets a length scale on the dual Yang-Mills where the non-commutative algebra grows and becomes relevant in the interaction of the fields. In fact, following~\cite{Imeroni2008} and~\eqref{fg}, the charges conserved from the isometries on ``$U(1) \times U(1)$'' generates the algebra
\begin{equation}
\label{comtal}
    \begin{aligned}
        [\phi_1, \phi_2] = i \eta,
    \end{aligned}
\end{equation}
where $\phi_1 = \frac{\tau}{L}, \phi_2 = \frac{x}{L}$ with $\int \phi_i = 2 \pi$ playing the role of the angles on the compact torus. Therefore, rescaling $\sqrt{\eta}$ as we did before, gives a radial scale $r \sim \sqrt{[x_1, x_2]} \approx L$ for the non-commutative algebra~\eqref{comtal}. One aspect of non-commutative algebra is the breaking of locality, which is also a common feature of the $\mathrm{T\bar{T}}$ deformation, with the locality also being broken near the cutoff $r_c$~\cite{GuicaTT}.

\subsubsection*{Effective coupling}

We follow~\cite{Seiberg_1999}, where the open string coupling $g_o$ is given by
\begin{equation}
    \begin{aligned}
        \frac{1}{g_{\mathrm{YM}}^2} = \frac{1}{g_s} \left (\frac{\det ( g+ B)}{\det(G)} \right )^{\frac{1}{2}}, 
    \end{aligned}
\end{equation}
where $g_c$ is the closed-string coupling, $g$ is the supergravity background metric, and $G$ is the so-called ``open-string metric'', defined by
\begin{equation}
    \begin{aligned}
        G_{ij} = g_{ij} - (B g^{-1} B)_{ij},
    \end{aligned}
\end{equation}
assuming $2 \pi \alpha' =1$. Then, $\det(G) = \frac{L^4 Q_1^2 r^2 \sin ^4(\psi ) \sin ^2(\text{$\phi $1})}{Q_5^2}$, $\det(g) = \frac{L^{12} Q_1^2 r^2 \sin ^4(\psi ) \sin ^2(\text{$\phi $1})}{Q_5^2 \left(r^4+L^4\right)^2}$ and $\det(g+B)=\frac{L^8 Q_1^2 r^2 \sin ^4(\psi ) \sin ^2(\text{$\phi $1})}{Q_5^2 \left( r^4+L^4\right)}$. Dividing both terms and taking the root, we obtain
\begin{equation}
    \begin{aligned}
        \frac{1}{g_{\mathrm{YM}}^2} = \frac{1}{g_s} \frac{L^2}{\sqrt{L^4 + r^4}}.
    \end{aligned}
\end{equation}
As $g_s^{-1} = e^{-\phi} = \sqrt{\frac{Q_5}{Q_1}} \sqrt{1+ ( Q_1 Q_5 )^2r^4} =\frac{1}{L^2}\sqrt{\frac{Q_5}{Q_1}} \sqrt{L^4+r^4} $, we obtain
\begin{equation}
    \begin{aligned}
        \frac{1}{g_{\mathrm{YM}}^2} = \sqrt{\frac{Q_5}{Q_1}} .
    \end{aligned}
\end{equation}
The open-string coupling is constant and equal to its value in the undeformed background. 

\subsubsection*{Supersymmetry, R-symmetry and rank of the group}

We demonstrated in the Appendix~\ref{SUSY} that the supersymmetry is preserved in the UV, with the total amount of supercharges being the same. We expect this to hold at any energy scale, as the internal group symmetry $SO(4)$ is preserved anywhere. Furthermore, the integrability calculations generally performed to simplify the equations of the supersymmetry variations of the fields can still be performed, as only the $\mathrm{AdS}_3$ is deformed, while $SO(1,1)$ is preserved.

Before discussing the gauge-group dynamics, we remind the reader of three different charges common in the literature. There is a quantized charge, a conserved charge, and a gauge-invariant (large gauge transformation) charge. The Page charge~\cite{Page1983}, $Q_{\text{page}} = \int_{\text{cycle}} e^B \wedge F$, is the one that is truly quantized, but it is not gauge invariant under $B \to B + d \Lambda$. The Maxwell charge $Q_{\text{Maxwell}} = \int_{\text{cycle}} F$ is conserved and gauge invariant, but not quantized (just as in electromagnetism, where quantization of charge $(q = ne)$ is imposed by hand, not derived from the Maxwell equations). Finally, the brane charge is gauge invariant, but neither conserved nor quantized, and is obtained by the integration of the equations of motion and Bianchi identities, $Q_{\text{brane}} \sim \int d ( \dots )$. As usual, we map the rank of the gauge group to the Page charge, see~\cite{Ferko2025}.

The $N_{5,1}$ group rank is preserved throughout the flow. There is a cancellation of the factors involving the deformation parameter $\eta$, and the internal part of the flux remains the same. On the other hand, the fields that would give rise to new groups, such as $N_3, N_{-1}$ or $N_{F_1}$, turns out to not have flux though a compact cycle. 

The fields satisfy the identities (see Appendix~\ref{UVT})
\begin{equation}\begin{aligned}
d F_7 = d H_3 = d F_1 = 0, \quad H \wedge F_5 = 0,
\end{aligned}\end{equation}
and therefore, the conserved charges are
\begin{equation}\begin{aligned}
Q_{-1} = \int F_9 - B \wedge F_7, \quad Q_1 = \int F_7 - B_2 \wedge F_5, \quad Q_3 = \int F_5 - B_2 \wedge F_3, \\
Q_5 = \int F_3 - B_2 \wedge F_1,Q_7 = \int F_1.
\end{aligned}\end{equation}
as every integrand above is exact. Moreover, for our background the fluxes simplifies considerable.\footnote{We highlight this is not always true, and generally the R-R fluxes will depend on the TsT parameter $\eta$.}. 

First of all, $F_9 - B \wedge F_7$ vanishes exactly. That is easy to see, as $F_9$ is related to $F_1$, which is obtained by truncating $F_{3 \mu \nu \rho}$ over the TsT components $x,t$. The $B$ balances the radial factor that arises when performing the Hodge duality at $F_1$ against $F_3$.

The fluxes of $F_5 - B_2 \wedge F_3$ and $F_1$ do not pass through a compact cycle. Instead, they extend along $dr$. We can show that $Q_{1,5}$ are the same as in the undeformed case, as $B_2 \wedge F_1$ and $B_2 \wedge F_5$ does not generate flux, while $\star F_7 = - F_3$ has a factor $\frac{r/L}{1+ r^4/L^4}$ that combined with the $\sqrt{g^{-1}_{xx} g^{-1}_{tt}}$ part of the Hodge duality operation gives $\frac{L^2}{r}$, exactly what we had for the undeformed solution, where we obtained $r \sqrt{g_{xx}^{-1} g_{tt}^{-1}} = \frac{L^2}{r}$.

Then,
\begin{equation}\begin{aligned}
N_5^{\eta} = 4 \pi^2 Q_5, \quad    N_1^{\eta} = 4 \pi^2 Q_1 V_{T_{4}}.
\end{aligned}\end{equation}
Therefore, the deformation preserves the rank of the groups in the quantum field theory, and therefore preserves the gauge group $SU(N_1) \times SU(N_5)$.

\subsection{Dual operator and Generalized Conformal Symmetry (GCS)}
\label{dual operator}

For the holographic map between operators and fields, we can analyze how the map works by studying the fields near the horizon. As an example, in the pure NS-NS deformed background the metric, at leading order near $r=0$, is given by
\begin{equation}
    \begin{aligned}
        \text{Pure NS }\; g_{ij} \sim \frac{r^2}{L^2} -\frac{r^4}{L^4} - \frac{\eta^2 r^6}{L^6},
    \end{aligned}
\end{equation}
and therefore, $d=2,\Delta=4$. The same calculation could be carried on for the dilaton, and that would lead to the conclusion that the deformed action contains a source with mass dimensions $-2$ and an operator with dimension $+4$.

Performing the same analysis for the R-R deformed $\mathrm{AdS}_3$, and adopting the non-topological perspective to contain $\eta$ explicit in the fields, we obtain the following perturbation near $r=0$,
\begin{equation}\begin{aligned}
\label{gg}
    g_{ij} \sim \frac{r^2}{L^2} + \eta^2\frac{r^6}{L^6} , \quad \delta e^{2 \phi} \sim e^{2 \phi_0}  - e^{2\phi_0} \eta^2\frac{r^4}{L^4}.
\end{aligned}\end{equation}
Based on the NS-NS, we would incorrectly conclude that the deformed term contains a source with mass dimensions $-4$ and an operator with dimension $+6$. In fact, we could write~\eqref{gg} as
\begin{equation}
    \begin{aligned}
        \delta O_i \sim \left ( \frac{r}{L} \right)^{d+c} + \left ( \frac{r}{L} \right)^{\Delta -d + c},
    \end{aligned}
\end{equation}
where $c$ is a generic constant, to obtain $c=2,d=2,\Delta = 6$.

The reason why the analysis for pure NS-NS backgrounds cannot be straightforwardly extended to R-R supported backgrounds lies in the powers of $\eta$ appearing in the leading terms of the expansion. In fact, in R-R supported backgrounds, the leading terms involve different powers of $\eta$, whereas all fields in pure NS-NS backgrounds scale in the same way. This can be seen by expanding the NS-NS fields in the two backgrounds and comparing their leading terms.
\begin{equation}
    \begin{aligned}
        \text{Pure NS-NS}=\; \delta g_{ij} \sim \eta \frac{r^4}{L^4}, \quad \delta g_s \sim \eta \frac{r^2}{L^2}, \quad \delta B_{ij} \sim \eta\frac{ r^4}{L^4}, \\
        \text{R-R supported} =\delta g_{ij} \sim \eta^2 \frac{r^6}{L^6}, \quad \delta g_s \sim \eta^2 \frac{r^4}{L^4}, \quad \delta B_{ij} \sim \eta\frac{ r^4}{L^4}.
    \end{aligned}
\end{equation}  
From the holographic perspective, the leading order of the perturbation should give the source. If we treat $\eta^2$ as the source, which is the $\Delta = 6$ perspective mentioned above, the $B$ field would have an awkward square root under the expansion, which is also in contradiction with the linear response theory expected in holography. 

Instead, by treating $\eta$ as the source, we would obtain that the operator has dimensions $\Delta = 4$. In fact, one further point in favor of the $\Delta = 4$ relies on a hidden symmetry within the deformed background. The dual operator breaks the conformal symmetry completely, but it still preserves a reminiscent part of it as a Generalized Conformal Symmetry (GCS) to any order. That can be seen by the fact that the whole content of fields on $\mathrm{AdS}_3$ is invariant under the transformation
\begin{equation}
\label{GCS}
    \begin{aligned}
        \text{GCS}: (r,x_i,\eta) \to \left(\frac{r}{\lambda}, \lambda x_i ,\lambda^2 \eta \right),
    \end{aligned}
\end{equation}
where $x^i$ are the $\mathrm{AdS}_3$ internal coordinates, or the $z,\bar{z}$ coordinates of $\mathrm{CFT}_2$.

Therefore, the dilatation operator $\mathcal{D}$ according to~\eqref{GCS} gives the conformal weight of $\eta$ in the dual $\mathrm{QFT}_2$ as $-2$, while $r$ and $x$ has weight of energy and space, $1$ and $-1$ respectively.

In general, the GCS is a generalized symmetry involving the coupling constant of the model. In the present case the coupling is invariant under it, with the TsT parameter playing the role of it. The GCS symmetry we found is also special, since for $\eta \to 0$ it reduces to the undeformed conformal model. Therefore, by treating~\eqref{GCS} as a smooth deformation, we can employ perturbative methods to determine how the dual operator breaks conformal symmetry at leading order.

Let $S$ be the action of the dual quantum field theory. When $\eta = 0$, the variation of the action under Weyl transformation on-shell gives
\begin{equation}
\label{deltas}
    \begin{aligned}
        \delta_{\omega} S_2 = \frac{\delta S}{\delta g^{\mu \nu}} \delta g^{\mu \nu} = - 2\omega\frac{\sqrt{g}}{2} T_{\mu \nu} g^{\mu \nu} \propto T^{\mu}_{\; \mu},
    \end{aligned}
\end{equation}
where we used $\delta g^{\mu \nu} = 2 \omega g^{\mu \nu}$. Imposing $\delta_{\omega} S_2 = 0$ on~\eqref{deltas} gives the traceless conditions of conformal models in $d=2$.

Now, the deformed action $S_{\eta}$ has an operator coupled to the current $\eta$, with $\eta$ being non-dynamical but transforming as a primary operator under the generalized Weyl symmetry. Then,
\begin{equation}
\label{dts2}
    \begin{aligned}
        \delta_{\omega} S_{\eta} = \frac{\delta S}{\delta g^{\mu \nu}} \delta g^{\mu \nu} + \frac{\delta S}{\delta \eta} \delta \eta = - 2\omega\frac{\sqrt{g}}{2} T_{\mu \nu} g^{\mu \nu} + \omega \sigma \eta \frac{\delta S}{\delta \eta},
    \end{aligned}
\end{equation}
where we used $\delta \eta = \sigma \omega \eta$.

To leading order, the deformed action $S_{\eta}$ is $S_{\eta} = S + \int d^2 x \eta \;O_{\eta}$, $\frac{\delta S}{\delta \eta}$ is the dual operator $\sqrt{g} \;O_{\eta}$. Therefore,~\eqref{dts2} imply
\begin{equation}
    \begin{aligned}
        T_{\mu \nu}^{(\eta)} g^{\mu \nu} = \sigma \eta  \mathcal{O}_{\eta} \Rightarrow \langle T_{\mu}^{\;\mu}\rangle = -2 \eta \langle \mathcal{O}_{\eta}\rangle,
    \end{aligned}
\end{equation}
where we used $\sigma = -2$, the weight of $\eta$.

Since $[T^{\mu}_{\; \mu}] = 2$ and $[\eta]=-2$, the leading dual operator $\mathcal{O}_n$ has conformal weight $[\mathcal{O}_n]=4$, and is responsible to breaks the conformal symmetry by deforming the trace of the energy-momentum tensor to a non-vanishing value.

As an implication of the different orders of $\eta$ appearing on the expansion, the dual operator is likely to be composed of nontrivial combinations of operators in the undeformed $\mathrm{CFT}_2$, and therefore is not evident that the deformation is solely generated by the usual $\mathrm{T\bar{T}} = \mathrm{\det} T_{\mu \nu}$. Rather, the latter may appear as one contribution to a more complicated operator. We are working along these lines in a future paper~\cite{Sousa20264}.

\subsection{Boundary conditions}
\label{bounds}

We briefly discuss the pure-Einstein $\mathrm{AdS}_3$ example, whose isometry is $\mathrm{SL(2,R)}^2$ and the ASG on the boundary is $\mathrm{Virasoro}^2$~\cite{Brown1986}.

The ASG is originally defined in the Einstein frame. Let a $d=3$ pure Einstein gravity action $S$,
\begin{equation}
    \begin{aligned}
        S = \frac{1}{16 \pi G} \int_{\mathcal{M}} (R - 2 \Lambda)\sqrt{|g|}.
    \end{aligned}
\end{equation}
For $\mathrm{AdS}_3$, the cosmological constant is negative $\Lambda = - \frac{1}{l^2}$ and given by the inverse of the length scale squared, $l^{-2}$. It has units of $\mathrm{[m]}^2$. To obtain the ASG, it is necessary to choose a specific boundary condition for the metric. For example, Brown-Henneaux~\cite{Brown1986} imposes a Dirichlet boundary condition at the conformal boundary $r \to \infty$ for pure $\mathrm{AdS}_3$ as
\begin{equation}
\label{cdt1}
    \begin{aligned}
        g_{ij} = r^2 \gamma_{ij} + O(1), \quad
        g_{ri} = O(r^{-3}), \quad
        g_{rr}= \frac{l^2}{r^2} + O(r^{-4}).
    \end{aligned}
\end{equation}
When $\gamma_{ij} = \eta_{ij}$, we have an asymptotic $\mathrm{AdS}_3$. The vectors that preserve the conditions~\eqref{cdt1} are the Killing vectors and a new set of vectors $\xi_i$. Those vectors generate a Virasoro$\times$ Virasoro algebra. By definition, the algebra is a boundary property, and the infinite set of vectors composing the ASG are not required to generate the same algebra in a generic point of spacetime.

The dilaton boundary condition we impose is
\begin{equation}
\label{ephi}
    \begin{aligned}
        \delta e^{2\phi} = -e^{2 \phi_0} \alpha(t,x) + O(\Delta r^2),
    \end{aligned}
\end{equation}
where $\alpha(t,x)$ only depends on the internal coordinates of the metric, which are the parallel coordinates of the plane. Condition~\eqref{ephi} implies that the flux $\hat{n}^{\mu} \partial_{\mu} e^{2 \phi}$ over the surface is smooth to first order in fluctuations. As the energy-momentum tensor demonstrates, the ``dilaton'' flux is given by $\hat{n}^{\mu} \partial_{\mu} e^{2 \phi}$, we should expect (calling $\Delta r = r - r_*$) 
\begin{equation}
\label{phib}
    \begin{aligned}
        j^0 = \oint \hat{n}^{\mu} \partial_{\mu} e^{2 \phi} \Rightarrow  j = \oint \hat{n}^r \partial_r e^{2 \phi} + \oint \hat{n}^r \partial_r \delta e^{2 \phi} = j^0 + O(\Delta r). 
    \end{aligned}
\end{equation}
For the $B_2$ Kalb-Ramond field, we simply impose a Dirichlet condition on its $tx$ coordinates,
\begin{equation}
\label{bv}
    \begin{aligned}
        \delta B_{tx} = 0 +  O(\Delta r).
    \end{aligned}
\end{equation}
As we are going to show in the variation of the action, the other components of $B$ are not relevant to the analysis.

Finally, the boundary conditions for the metric are 
\begin{equation}
\label{gv}
    \begin{aligned}
        g_{ij}^{i = j} = \frac{r^2/L^2}{1 + r^4/L^4} e^{2 \omega(x,y)} \eta_{ij} + O(1) \quad g_{ij}^{i \neq j} = O(\Delta r), \quad
        g_{ri} = O(\Delta r), \\
        g_{rr}= 1+ O(\Delta r).
    \end{aligned}
\end{equation}
See~\cite{Troessaert2013} for a similar proposal on pure gravity at infinity.

We start with the metric variation. The Lie derivative and the variation of the metric are defined as
\begin{equation}
    \begin{aligned}
        \mathcal{L}_{\xi} g_{ij} = \delta g_{ij} = \xi^n \partial_n g_{ij} + g_{im} \partial_j \xi^m + g_{mj} \partial_i \xi^m.
    \end{aligned}
\end{equation}
We have three equations, for the index $rr,rx,xy$. The vector $\xi$ can be decomposed as $\xi = \xi^r \partial_r + \xi^i \partial_i$, where $i=t,x$. We first consider the $rr$ component.
\begin{equation}
\label{rr}
    \begin{aligned}
        \mathcal{L}_{\xi} g_{rr} = \xi^r \partial_r g_{rr} +2 g_{rr}\partial_r \xi^r =\xi^r \partial_r \frac{L^2}{r^2} + \frac{2L^2}{r^2} \partial_r \xi^r = 0,
    \end{aligned}
\end{equation}
with solution $\xi^r = \alpha(t,x) r + O(\Delta r^2)$. Now, the $ri$ equation is
\begin{equation}
\label{ri}
    \begin{aligned}
        \mathcal{L}_{\xi} g_{ri} = \xi^r \partial_r g_{ri} + g_{rj} \partial_i \xi^j + g_{ij} \partial_r \xi^j =  \frac{L^2 \left(\partial_i \alpha(t,x) \mp\frac{r^3 \partial_r\xi^i}{L^4+r^4}\right)}{r},
    \end{aligned}
\end{equation}
with $-$ for $t$ and $+$ for $x$. We can solve~\eqref{ri} exactly.
\begin{equation}
    \begin{aligned}
        \xi^i = \frac{1}{2} F^i(x,t) \;\mp \;\partial_i \alpha(t,x) \left ( \frac{L^4}{2 r^2} - \frac{r^2}{2}\right) + O(\Delta r^2),
    \end{aligned}
\end{equation}
where $F^{i=t,x} = (F^t(x,t),F^x(x,t))$. The last equation concerns the $ij$ components,
\begin{equation}
\label{ij}
    \begin{aligned}
        \mathcal{L}_{\xi} g_{ij} = \xi^r \partial_r g_{ij} + g_{in} \partial_j \xi^n + g_{jn} \partial_i \xi^n \\
        = 
        r \alpha(t,x) \partial_r \frac{r^2/L^2}{1+ r^4/L^4} \delta_{ij} + \frac{r^2/L^2}{1+r^4/L^4} \delta_{in} \partial_j \xi^n - \frac{r^2/L^2}{1+r^4/L^4} \delta_{jn} \partial_i \xi^n .
    \end{aligned}
\end{equation}
For $i \neq j$, we have
\begin{equation}
    \begin{aligned}
        \delta g_{ij} = \frac{L^2 \left(2 \left(L^4-r^4\right) \partial_{tx} \alpha +r^2 \left(\partial_t F_x-\partial_x F_t\right)\right)}{2 \left(L^4+r^4\right)}.
    \end{aligned}
\end{equation}
We assume $\partial_t F_x = \partial_x F_t$, and therefore,
\begin{equation}
    \begin{aligned}
        \delta g_{ij} = 0 +O(\Delta r).
    \end{aligned}
\end{equation}
Now, we are left with the $i=j$ equation.
\begin{equation}
    \begin{aligned}
        \delta g_{tt} = \frac{L^2 \left(\left(L^8-r^8\right) \partial_t^2 \alpha(t,x) +r^2 \left(-2 \left(L^4-r^4\right) \alpha(t,x)-\left(L^4+r^4\right) \partial_t F_t\right)\right)}{\left(L^4+r^4\right)^2} =\\
        -\frac{r^2/L^2}{(1+ r^4/L^4)} \partial_t F_t + \frac{L^2 \left(\left(L^8-r^8\right) \partial_t^2 \alpha(t,x) +r^2 \left(-2 \left(L^4-r^4\right) \alpha(t,x) \right)\right)}{\left(L^4+r^4\right)^2} =\\
        - \frac{r^2/L^2}{1+r^4/L^4} \partial_t F_t + O(\Delta r),
    \end{aligned}
\end{equation}
and similarly for $\delta g_{xx}$, but with $\partial_x F_x$.
If we want the deformation to be a Weyl factor, $e^{2 \omega} \eta_{ij}$, we need to impose
$\partial_t F_t = \partial_x F_x$.

In summary, the functions $F_{t,x}$ satisfy the Cauchy-Riemann equations on Minkowski spacetime,
\begin{equation}
    \begin{aligned}
        \partial_x F_t = \partial_t F_x, \quad \partial_t F_t = \partial_x F_x.
    \end{aligned}
\end{equation}
Then, the vectors that satisfy the boundary conditions are
\begin{equation}
    \begin{aligned}
        \xi^x = \frac{1}{2} F_x+ \partial_x \alpha( \frac{L^4}{2r^2} - \frac{r^2}{2} ) + O(\Delta r^2),\quad
        \xi^t = \frac{1}{2} F_t - \partial_t \alpha ( \frac{L^4}{2r^2} - \frac{r^2}{2} ) + O(\Delta r^2), \\
        \xi^r = r \alpha(t,x) + O(\Delta r^2),
    \end{aligned}
\end{equation}
Now, we can study the variation for $e^{2\phi}$ and $B_2$. First, we study the dilaton. Using the notation $e^{2 \phi} = \frac{e^{2\phi_0}}{1+ r^4/L^4}$,
\begin{equation}
    \begin{aligned}
        \delta e^{2 \phi} = \xi^r \partial_r e^{2 \phi} = -e^{2 \phi_0} \alpha(t,x)\frac{4 r^4/L^4}{\left(r^4/L^4+1\right)^2} = -e^{2 \phi_0} \alpha(t,x) + O(\Delta r^2).
    \end{aligned}
\end{equation}
For the $B_2$ field, since the action contains the contraction $H^{rij} B_{ij}$, we only need to calculate the variation for the indices $i=t,j=x$. So,
\begin{equation}
\label{deltab}
    \begin{aligned}
        \delta B_{ij} = \xi^r \partial_r B_{ij} + B_{im} \partial_{j} \xi^m + B_{mj} \partial_{i} \xi^m  = \xi^r \partial_rB_{ij} + B_{ij} ( \partial_j \xi^j + \partial_i \xi^i) = \\
        \frac{i  L^3}{4} \Bigl [ L\left( 4\alpha(t,x) +\partial_t F_t +\partial_x F_x \right) +\\
        2(L-r) \left( 2L^2\left( \partial_x^2 \alpha(t,x) -\partial_t^2 \alpha(t,x) \right) -\partial_t F_t -\partial_x F_x \right) \Bigr] = \\
        \frac{i  L^4}{4}\left( 4\alpha(t,x) +\partial_t F_t +\partial_x F_x \right) + O(\Delta r),
    \end{aligned}
\end{equation}
The leading order of~\eqref{deltab} can be forced to vanish by solving for $\alpha$,
\begin{equation}
\label{te}
    \begin{aligned}
        \alpha(t,x) = - \frac{1}{4} ( \partial_t F_t + \partial_x F_x).
    \end{aligned}
\end{equation}
We now study the variation of the action under the boundary conditions chosen. The type IIB action is
\begin{equation}
    \begin{aligned}
        S = \frac{1}{16 \pi g} \left(\int d^{10} x\sqrt{g} \left( e^{-2\phi} \mathcal{L} + \mathcal{L}_1 \right) + 2 \int d^9 x \sqrt{h} e^{-2 \phi} \mathcal{L}_2 \right) = S_{\mathrm{IIB}}  + S_{GH},
    \end{aligned}
\end{equation}
and we want to vary it with respect to the fields. $\mathcal{L}$ is the NS-NS part of the action, $\mathcal{L}_1$ is the R-R part, and $\mathcal{L}_2$ is the extrinsic curvature term for the surface,
\begin{equation}
    \begin{aligned}
        \mathcal{L} = R + 4 (\partial \phi)^2 - \frac{|H|^2}{2}, \\
        \mathcal{L}_1 = - \frac{|F_1|^2}{2} - \frac{|F_3|^2}{2} - \frac{|F_5|^2}{4} - \frac{1}{2} C_4 \wedge H_3 \wedge F_3. \qquad \mathcal{L}_2 = \mathrm{K}
    \end{aligned}
\end{equation}
In the next section, we will show that the set of vectors $\xi^i$, together with $\alpha(t,x)$, gives $\delta S = 0 + O(\Delta r)$. Since the variation of the action involves a lengthy calculation, we split it into three parts corresponding to $\mathcal{L}$, $\mathcal{L}_1$ and $\mathcal{L}_2$. 

\subsubsection*{NS-NS $\mathcal{L}$}

First, the NS-NS part gives
\begin{equation}
    \begin{aligned}
        \delta S = \int d^{10} x  \sqrt{g}  e^{-2\phi} \left(\underbrace{\frac{\delta\sqrt{g}}{\sqrt{g}} \mathcal{L}}_{\delta \sqrt{g}} - \underbrace{2 \mathcal{L}  \delta\phi}_{\mathcal{L} \delta e^{-2\phi} } + \underbrace{\delta R + 4 \delta((\nabla\phi)^2) - \frac{1}{2} \delta(\vert{}H\vert{}^2)}_{\delta \mathcal{L}} \right).
    \end{aligned}
\end{equation}
That simplifies to
\begin{equation}
    \begin{aligned}
        \delta S = \int d^{10}x  \sqrt{g} e^{-2\phi} \left( - \frac{1}{2} g_{\mu\nu} \mathcal{L} \delta g^{\mu \nu}-2 \mathcal{L} \delta\phi \right) \\
        + \int d^{10}x  \sqrt{g} e^{-2\phi} \left( R_{\mu\nu} + 4 \partial_\mu\phi \partial_\nu\phi - \frac{1}{2} H_{\mu\alpha\beta} H_\nu{}^{\alpha\beta}  \right) \delta g^{\mu\nu} \\
        + \int d^{10}x  \sqrt{g} e^{-2\phi} \left( g^{\mu\nu}\delta R_{\mu\nu} - H^{\mu\nu\rho} (\delta H)_{\mu\nu\rho}  + 8 g^{\mu\nu} \partial_\mu\phi \partial_\nu(\delta\phi) \right).
    \end{aligned}
\end{equation}
We integrate by parts, use the Palatini identity on the variation of the Ricci tensor $g^{\mu\nu}\delta R_{\mu\nu} = \nabla_\rho\left( g^{\mu\nu}\delta\Gamma^\rho_{\mu\nu} -g^{\mu\rho}\delta\Gamma^\lambda_{\mu\lambda} \right)$, and use the equation of motion,
\begin{equation}
    \begin{aligned}
        \frac{\delta S}{\delta O^i}= 0,
    \end{aligned}
\end{equation}
to obtain
\begin{equation}
    \begin{aligned}
        \delta S = \int d^{10}x \partial_{\xi} \sqrt{g} e^{-2\phi}\Bigl (8 g^{\mu \xi} \partial_\mu\phi  \delta\phi + g^{\mu\nu}\delta\Gamma^\xi_{\mu\nu} -g^{\mu \xi}\delta\Gamma^\lambda_{\mu\lambda} \\
        -2 (\partial_\nu \phi) \delta g^{\xi\nu} + 2 (\partial^\xi \phi) g_{\mu\nu} \delta g^{\mu\nu}  - H^{\xi\nu\rho}  \delta B_{\nu \rho}\Bigr ).
    \end{aligned}
\end{equation}
We can now use Stokes theorem on the radial surface located at $r=r_*$, with the normal vector parallel to the radial direction $\hat{r}$,
\begin{equation}
    \begin{aligned}
        \delta S = \int d^{9}x \sqrt{h} e^{-2\phi}n_{r}  \Bigl (8 g^{\mu r} \partial_\mu\phi  \delta\phi + g^{\mu\nu}\delta\Gamma^r_{\mu\nu} -g^{\mu r}\delta\Gamma^\lambda_{\mu\lambda} \\
        -2 (\partial_\nu \phi) \delta g^{r\nu} + 2 (\partial^r \phi) g_{\mu\nu} \delta g^{\mu\nu} - H^{r\nu\rho}  \delta B_{\nu \rho}\Bigr) .
    \end{aligned}
\end{equation}

\paragraph*{Metric}

The Christoffel symbols are
\begin{equation}
\label{gmij}
    \begin{aligned}
        \Gamma^r_{ab} = \frac{1}{2} g^{rj} ( \partial_a g_{jb} + \partial_b g_{ja} - \partial_j g_{ab}) = \frac{-h^{rr}}{2} \partial_r h_{ab} , \\
        \Gamma^a_{ra} = \frac{1}{2} g^{aj} ( \partial_a g_{jr} + \partial_r g_{ja} - \partial_j g_{ra}) = \frac{1}{2} h^{ab} \partial_r h_{ab} , 
    \end{aligned}
\end{equation}
and consequently, the Palatini vector $v^r = h^{ab}\delta\Gamma^r_{ab}
-h^{rr}\delta\Gamma^a_{ra}$ can be rewritten as
\begin{equation}
    \begin{aligned}
        v^r = -\frac{h^{ab}}{2} \delta (h^{rr}\partial_r h_{ab} ) - \frac{h^{rr}}{2} \delta (h^{ab} \partial_r h_{ab}).
    \end{aligned}
\end{equation}
Substituting the expressions for $h$ and $\delta h$, we obtain
\begin{equation}
    \begin{aligned}
        v^r = \frac{8 \alpha(t,x) + 4 L^2 \left(\partial^2_x \alpha(t,x)-\partial_t^2 \alpha(t,x) \right)}{L } +O(\Delta r) = \frac{8 \alpha(t,x)}{L } + O(\Delta r),
    \end{aligned}
\end{equation}
and therefore
\begin{equation}
\label{deltas1}
    \begin{aligned}
        \int d^9x \sqrt{h} e^{-2 \phi} n_r v^r \Big |_{r=r_*}= \int d^9x \sqrt{h} e^{-2\phi_0}(1+r^4/L^4) \frac{L}{r} \frac{8 \alpha(t,x)}{L } \Big |_{r=r_*} \\
        = \int d^9 x \sqrt{h} e^{-2\phi_0} \frac{16 \alpha(t,x)}{L} .
    \end{aligned}
\end{equation}
There is also the $ -2 (\partial_\nu \phi) \delta g^{r\nu} + 2 (\partial^r \phi) g_{\mu \nu} \delta g^{\mu \nu}$ contribution. The first term vanishes, as $\delta g_{ri} = 0 + O(\Delta r)$, and the second can be rewritten as
\begin{equation}
    \begin{aligned}
         2 (\partial^r \phi) g_{\mu \nu} \delta g^{\mu \nu}  = - 2 g_{rr}^{-1} \partial_r \phi g^{\eta \alpha} \delta g_{\eta \alpha} =  \frac{8 r^9 \left(\partial_t F_t + \partial_x F_x\right)}{\left(L^5+L r^4\right)^2} =  \frac{2}{L} (\partial_x F_x + \partial_t F_t) \\
         = - \frac{8 \alpha(t,x)}{L}.
    \end{aligned}
\end{equation}
Thus,
\begin{equation}
\label{delta s2}
    \begin{aligned}
        \int d^9x \sqrt{h} e^{-2 \phi} 2 \partial^r \phi g_{\mu \nu} \delta g^{\mu \nu} =- \int d^9x \sqrt{h} e^{-2\phi_0} \frac{16 \alpha(t,x)}{L}.
    \end{aligned}
\end{equation}
and therefore, summing~\eqref{deltas1} and~\eqref{delta s2}, we see the metric contribution to $\delta S$ vanishes at $r_*$,
\begin{equation}
\label{gvariation}
    \begin{aligned}
        \delta S \Big |_{g, r=r_*} =0.
    \end{aligned}
\end{equation}

\paragraph*{$B$ field}

Now, for $B_{tx}$,
\begin{equation}
    \begin{aligned}
        S = \int d^{10}x \sqrt{g} \;\partial_r (H_{rtx} \delta B^{tx} ) + (\dots)\delta B_{ij}.
    \end{aligned}
\end{equation}
The last term can be ignored on-shell, and the first term gives the contribution to the current flowing through the surface. As we have seen, $\delta B_{tx}$ is also first order in $\Delta r$, and therefore 
\begin{equation}
    \begin{aligned}
        \delta S \Big |_{B, r_*} = 0
    \end{aligned}
\end{equation}

\paragraph*{$\phi$ dilaton}

The only part of the $\mathcal{L}_1$ left to evaluate is the $\phi$. Then,
\begin{equation}
    \begin{aligned}
        \delta S \Big |_{ \phi,r_*}= \int d^{9}x \sqrt{h} e^{-2\phi}n_{r}  \left (8 g^{r r} \partial_r\phi  \delta\phi\right) \Big|_{r=r_*}.
    \end{aligned}
\end{equation}
For $\phi$, we use $\delta \phi =  \frac{\delta e^{2 \phi}}{2} e^{-2 \phi}$, so
\begin{equation}
\label{phivariation}
    \begin{aligned}
        \delta S \Big |_{\phi,r_*} = \int d^{9}x \sqrt{h} e^{-4\phi}n_{r}  \left (4 g^{r r} \partial_r\phi  \delta e^{2\phi}\right) + O(\Delta r) \Big|_{r=r_*} =  \\
        \int d^9x \sqrt{h} e^{-2 \phi_0} \left ( \frac{8 \alpha(t,x) r^4 \left(\frac{r^4}{L^4}+1\right)}{ L^5}\right) \Big |_{r=r_*} = 
        \int d^9x \sqrt{h} e^{-2 \phi_0} \frac{16 \alpha(t,x)}{L},
    \end{aligned}
\end{equation}
where we expanded around $r=L$, and substituted~\eqref{ephi}. Then, $\delta \phi$ gives a finite contribution for $\delta S$. That is expected, since the leading term in its variation is of order $1$, and not $O(\Delta r)$. As we are going to see next, the variation~\eqref{phivariation} is exactly canceled by the Gibbons Hawking term that is necessary to be introduced on the action, as we explained before in Section~\ref{brown}.

\subsubsection*{Gibbons Hawking $\mathcal{L}_2$}

To calculate the variation of the Gibbons-Hawking action, we need to consider again the variation of the NS-NS fields. We have
\begin{equation}
\label{delta gw}
    \begin{aligned}
        2 \delta\int d^9x \sqrt{h} e^{-2 \phi} K = 2 \int d^{9} x\sqrt{h} e^{-2 \phi} \left ( \underbrace{\left(\frac{1}{2} h^{\alpha \beta} \delta h_{\alpha \beta} - 2 \delta \phi\right )}_{\kappa }K + \delta K \right),
    \end{aligned}
\end{equation}
where $h$ is the induced metric, and therefore $\alpha,\beta = t,x$. First, we show the $\kappa$ term vanishes. The metric variation within it is
\begin{equation}
\label{varhabab}
    \begin{aligned}
        \frac{1}{2}h^{ab}\delta h_{ab} =\\
        \frac{1}{2} \left(\frac{\left(L^4- r^4\right) \left(\partial^2_x \alpha(t,x)-\partial^2_t \alpha(t,x) \right)}{r^2}+\frac{4 \left(L^4-r^4\right) \alpha(t,x)}{L^4+ r^4}+\partial_t F_t + \partial_x F_x\right) = \\
        \frac{4 r^4}{L^4 + r^4} \alpha(t,x),
    \end{aligned}
\end{equation}
where we substitute~\eqref{te} and used the Cauchy-Riemann conditions. The dilaton variation is
\begin{equation}
\label{vardelta}
    \begin{aligned}
        -2 \delta \phi = - e^{-2 \phi} \xi^r \partial_r e^{2 \phi}  = - \frac{4 r^4}{L^4 +  r^4} \alpha(t,x).
    \end{aligned}
\end{equation}
\eqref{vardelta} and~\eqref{varhabab} exactly cancel each other, and then $\kappa=0$. Thus, the only term relevant in~\eqref{delta gw} is $\delta K$. Remembering that $K = \frac{1}{2} n^r h^{ab} \partial_r h_{ab}$, $\delta n^r = 0 $ because it is not a degree of freedom, $\delta K$ can be written in terms of $\delta h$ as
\begin{equation}
\label{delta kk}
    \begin{aligned}
        \delta K = \frac{1}{2} n^r (\delta h^{ab} \partial_r h_{ab}+h^{ab} \partial_r \delta h_{ab}) = \frac{1}{2} n^r ( - h^{ac} \delta h_{cd} h^{db} \partial_rh_{ab} + h^{ab} \partial_r \delta h_{ab}).
    \end{aligned}
\end{equation}
Substituting the fields and summing over $t,x$, we obtain~\eqref{delta kk} to be
\begin{equation}
\label{delta k2}
    \begin{aligned}
        \delta K = -\frac{16 L^3 r^4}{(L^2 + r^4)^2} \alpha(t,x) = -\frac{4}{L} \alpha(t,x) + O(\Delta r).
    \end{aligned}
\end{equation}
Finally, substituting~\eqref{delta k2} in~\eqref{delta gw}, and using $e^{-2 \phi} = 2 e^{-2 \phi_0} + O(\Delta r)$, we obtain
\begin{equation}
\label{delta K final}
    \begin{aligned}
        \delta S \Big |_{K, r_*} = 2 \;\delta\int d^9x \sqrt{h} e^{-2 \phi} K  = - \int d^9 x \sqrt{h} e^{- 2\phi_0} \frac{16 \alpha(t,x)}{L} + O(\Delta r).
    \end{aligned}
\end{equation}
As expected, the term coming from~\eqref{delta K final} exactly cancels the dilaton variation~\eqref{phivariation}.

\subsubsection*{R-R $\mathcal{L}_1$}

Finally, we need to obtain the variation from the R-R part of the action. Regardless of the number of indices, the calculation is straightforward, and we reproduce it here.

As explained in the Appendix~\eqref{sugra}, the $F_p$ forms are given by
\begin{equation}
    \begin{aligned}
        F_1 = d C_0, \quad F_3 = d C_2 - C_0 \wedge H_3, \quad F_5 = d C_4 - C_2 \wedge H_3,
    \end{aligned}
\end{equation}
and then (ignoring $\delta g$, as it will be always on shell in that case)
\begin{equation}
    \begin{aligned}
        \delta \int d^{10} x  \sqrt{g}  \frac{|F_1|^2}{2} = \int d^{10} x \sqrt{g} \;F_1 \cdot \delta F_1 = \int d^{10} x \partial_r \sqrt{g} ( F_{1i} \delta C_0) \\
        - \int d^{10} x \sqrt{g} \partial_i F_{1i} \delta C_0.
    \end{aligned}
\end{equation}
Only the first term is non-vanishing on-shell, contributing to the boundary flux. The same logic follows for the other two $|F_i|^2$ terms,
\begin{equation}
\label{delta F3}
    \begin{aligned}
        \delta \int d^{10} x \sqrt{g} \frac{|F_3|^2}{2} = \int d^{10} x \sqrt{g} F_3 \cdot \delta F_3 = \\
        \int d^{10} x \sqrt{g} F_3 \cdot (d \delta C_2 - \delta C_0 \wedge H_3 - C_0 \wedge d \delta B_2) = \\
        \int d^{10}x \partial_r (\sqrt{g} (F^{rij}_3 \delta C_{2ij} - F^{rij}_3 C_0 \delta B_{ij}))         +\int d^{10} x\; (\dots) \delta O_i,
    \end{aligned}
\end{equation}
but since $\delta B_{ij}$ is already of order $O(\Delta r)$,~\eqref{delta F3} simply reduces to
\begin{equation}
    \begin{aligned}
        \delta \int d^{10} x \sqrt{g} \frac{|F_3|^2}{2} = \int d^{10}x \partial_r (\sqrt{g} (F^{rij}_3 \delta C_{2ij} ) + O(\Delta r),
    \end{aligned}
\end{equation}
and the same reasoning applies to $F_5$,
\begin{equation}
    \begin{aligned}
        \delta \int d^{10} x \sqrt{g} \frac{|F_3|^2}{4} = \frac{1}{2} \int d^{10}x \partial_r (\sqrt{g} (F^{rijmn}_5 \delta C_{4ijmn} ) + O(\Delta r).
    \end{aligned}
\end{equation}
For the topological term in $\mathcal{L}_1$, we can show it vanishes in a trivial way. In fact, its variation is
\begin{equation}
\label{topolog}
    \begin{aligned}
        \delta \int C_4 \wedge  H_3 \wedge F_3 = \delta \int (C_4 \wedge dB_2 \wedge  d C_2 ) = \int d( C_4 \wedge H_3 \wedge \delta C_2) + O(\Delta r),
    \end{aligned}
\end{equation}
where we used $\delta B_2 = O(\Delta r)$.~\eqref{topolog} vanishes because $C_4 \wedge H_3 = 0$, as will become clear when we obtain the explicit expression of $C_{4,2}$. 

So far, we have seen that
\begin{equation}
    \begin{aligned}
        \frac{1}{2} \delta \int d^{10}x \sqrt{g} |F_p|^2 \sim \int d^{10}x \partial_r (\sqrt{g} F_{p}^{r i_1 \dots i_{o-1}} \delta C_{i_1 \dots i_{p-1}}).
    \end{aligned}
\end{equation}
It is worth stressing the factor of $p!$ arising from the convention used for $|F_p|^2$ is canceled in the contraction $F \cdot C$. In fact, for p-forms satisfying the relation 
\begin{equation}
\label{cc2c2}
    \begin{aligned}
        C_{i_1 \dots i_n} = c_n(r) \epsilon_{i_1 \dots i_n},
    \end{aligned}
\end{equation}
the variation is
\begin{equation}
    \begin{aligned}
        \delta C_{i_1 \dots i_n}  = ( \xi^r \partial_r c_n + c_n \partial_i \xi^i) \epsilon_{i_1 \dots i_n},
    \end{aligned}
\end{equation}
and since the field strength is $F^{r i_1 \dots i_n} = Q_n \epsilon^{i_1 \dots i_n}$, the total contraction gives
\begin{equation}
\label{delta F}
    \begin{aligned}
        \delta |F_n|^2 = \frac{2}{n!} Q_n ( \xi^r \partial_r c_n + c_n \partial_i \xi^i) \epsilon_{i_1 \dots i_n} \epsilon^{i_1 \dots i_n} = 2 Q_n (\xi^r \partial_r c_n + c_n \partial_i \xi^i),
    \end{aligned}
\end{equation}
and the $1/n!$ is canceled with $\epsilon_{i_1 \dots i_n} \epsilon^{i_1 \dots i_n} = n!$. 

The only boundary contribution arising from our R-R fields satisfies the relation~\eqref{cc2c2}. Then, substituting $\xi$ on~\eqref{delta F}, we obtain
\begin{equation}
    \begin{aligned}
        \delta |F|_n^2 = 2 Q_n ( r \alpha(t,x) \partial_r c_n + \frac{c_n}{2} (\partial_t F_t + \partial_x F_x) ) + O(\Delta r) = 2 Q_n ( r \partial_r c_n - 2 c_n )\alpha(t,x) \\
        + O(\Delta r).
    \end{aligned}
\end{equation}
This is as far as we can go without using the explicit expressions for the p-forms. We can calculate the $C_p$ fields directly from the supergravity solution, up to a closed form. The $C_0$ was already obtained before, and one can show that $C_{2,4}$ are equal to
\begin{equation}
\label{Cs fields}
    \begin{aligned}
        C_2 =  \frac{ Q_5r^2 }{ \left( \eta^2 r^4+ Q_1 Q_5\right)} dt \wedge dx+2 Q_5\phi_2 \sin ^2\psi  \sin \phi_1 d \phi_1 \wedge d \psi, \\
        C_4 = \frac{-2i\eta Q_5r^4\phi_2\sin^2\psi\sin\phi_1 }{\eta^2r^4+ Q_1Q_5}dt \wedge dx\wedge d\phi_1\wedge d\psi.
    \end{aligned}
\end{equation}
Notice that these are precisely what we obtained by resolving the double T-dual background in Section~\ref{resolved}.

Following that, the $Q_p$ values from $F_p^{i_1 \dots i_p}$ are
\begin{equation}
\label{Fs fields}
    \begin{aligned}
        Q_0 = \frac{2 i r}{Q_1} g_{rr}^{-1} = \frac{2 i r^3}{Q_1 L^2},\\
        Q_2 = \frac{2 L^4/Q_1 r}{L^4 + r^4} g_{rr}^{-1} g_{tt}^{-1} g_{xx}^{-1} =  - \frac{2 (L^4 +  r^4)}{L^2 Q_1 r}, \quad Q_4 = \frac{2 i r}{Q_5} g_{rr}^{-1} g_{y_i}^{-4} = \frac{2 i  Q_5 r^3}{L^2 Q_1^2}.
    \end{aligned}
\end{equation}
Finally, substituting~\eqref{Cs fields} and~\eqref{Fs fields} into~\eqref{delta F}, and carefully checking whether the contraction $C \cdot F$ has components with common indices, we find the variation of the norm of the p-forms contributing to the boundary is given by
\begin{equation}
\label{variations}
    \begin{aligned}
        \delta |F_1|^2 = - 4 \alpha(t,x) \frac{Q_5^{3/4}}{Q_1^{5/4}}, \quad \delta |F_3|^2 = 4 \alpha(t,x) \frac{Q_5^{3/4}}{Q_1^{5/4}}, \quad \delta |F_5|^2 = 0, \quad \delta (C_4 \wedge H_3 \wedge F_3)  = 0.
    \end{aligned}
\end{equation}
The negative sign in $\delta F_1$ comes from its complex-valued. Therefore,
\begin{equation}
    \begin{aligned}
        \delta\int d^{10} x \sqrt{g} \mathcal{L}_1 =  -\int d^{10} x \frac{\sqrt{g}}{2} (\delta |F_1|^2 + \delta |F_3|^2) = 0 +O(\Delta r),
    \end{aligned}
\end{equation}
which means that the R-R fields make no finite contribution at the boundary at leading order in $\Delta r$.

Summarizing the results, the action $S_{\mathrm{IIB}} = \int d^{10} x\sqrt{g} ( e^{-2 \phi}\mathcal{L} + \mathcal{L}_1)$ gives a boundary term coming form $\delta \phi$,
\begin{equation}
    \begin{aligned}
        \delta S_{\mathrm{IIB}} \Big|_{r=r_*}= \int d^9 x \sqrt{h} e^{-2 \phi_0} \frac{16 \alpha(t,x)}{L} + O(\Delta r),
    \end{aligned}
\end{equation}
which is exactly canceled by the Gibbons-Hawking term,
\begin{equation}
    \begin{aligned}
        \delta S_{\mathrm{GW}} \Big|_{r=r_*}= -\int d^9 x \sqrt{h} e^{-2 \phi_0} \frac{16 \alpha(t,x)}{L} + O(\Delta r).
    \end{aligned}
\end{equation}
Therefore, the total action of our model, consisting of the type IIB supergravity action supplemented by a surface correction acting as a counterterm, satisfies
\begin{equation}
    \begin{aligned}
        \delta S = 0 + O(\Delta r).
    \end{aligned}
\end{equation}

\subsection{Asymptotic Symmetry Group (ASG)}
\label{ASG}

We show that the set of generators $\xi_n$ at $r_*$ satisfying~\eqref{phib},~\eqref{bv}, and~\eqref{gv} generates a classical Witt$\times$Witt algebra, which can then be promoted to a Virasoro algebra.

The vectors components are
\begin{equation} \begin{aligned} 
\xi^x = \frac{1}{2} F_x +\frac{1}{4} \partial_x (\partial_xF_x+\partial_t F_t) ( \frac{L^4}{2r^2} - \frac{r^2}{2} ) + O(\Delta r^2),\\
\xi^t = \frac{1}{2} F_t - \frac{1}{4} \partial_t (\partial_xF_x+\partial_t F_t) ( \frac{L^4}{2r^2} - \frac{r^2}{2} ) + O(\Delta r^2),\\ \xi^r = -\frac{r}{4} (\partial_t F_t + \partial_x F_x)+ O(\Delta r^2).
\end{aligned} \end{equation}
To obtain the algebra, we first decompose in the coordinates $+-$ and its modes. We can add and subtract the $t$ and $x$ components of $\xi$, and call $f(r) = \frac{L^4}{2r^2} - \frac{r^2}{2}$, to obtain
\begin{equation}
    \begin{aligned}
        \xi^+ = \xi^x + \xi^t = \frac{1}{2} (F_x + F_t) + \frac{1}{4} (\partial_x - \partial_t)(\partial_x F_x + \partial_t F_t) f(r) = \\ T_+(x^+) -  T''_-(x^-) f(r), \\
        \xi^- = \xi^t-\xi^x = \frac{1}{2} ( F_t - F_x) - \frac{1}{4} (\partial_t + \partial_x)(\partial_x F_x + \partial_t F_t) f(r) =\\T_-(x^-) - T''_+(x^+) f(r), \\
        \xi^r =- \frac{r}{4} (\partial_t F_t + \partial_x F_x) = -\frac{r}{2} (T'_-(x^-) + T_+'(x^+)),
    \end{aligned}
\end{equation}
where we used $x^+ = t+x, \quad x^-  = t-x, \quad T_+ = \frac{1}{2}( F_t + F_x),\quad T_- = \frac{1}{2}(F_t - F_x)$, and the Cauchy-Riemann equations imply that $\partial_+ T_- = \partial_- T_+ = 0$.

We can decompose the vectors $\xi$ in two sets, those with $T^+ = 0$ and those with $T^- = 0$. Since the two sets are equivalent, we expect them to yield the same algebra. We choose to work with $T^+$. Assuming $T^- = 0$, we obtain
\begin{equation}
    \begin{aligned}
        \xi =  T_+(x^+) \partial_+ - T''_+(x^+) f(r)  \partial_- - \frac{r}{2} T_+'(x^+) \partial_r.
    \end{aligned}
\end{equation}
We expand the stress tensor in modes, $T_+ = \sum_n e^{inx^+} T_n$. We obtain
\begin{equation}
\label{xin}
    \begin{aligned}
        \xi_n =  e^{i n x^+}\left( T_n \partial_+ +n^2 f(r) T_n \partial_- - \frac{inr}{2} T_n \partial_r\right).
    \end{aligned}
\end{equation}
There are two alternatives for the algebra of the vectors $\xi^n$. Either we interpret $\xi$ as a vector living in the bulk but taking value at $r=r_*$, which means that all three components in~\eqref{xin} are necessary, including the radial one, or we consider only the components of the vector tangent to the surface $r=r_*$, i.e., $x^{\pm}$. As it turns out, both alternatives, bulk and tangent, generates a Witt $\times$ Witt algebra, although the former requires a more careful analysis, as the commutator is modified. We discuss both cases here.

For the tangent vectors, call it $\xi^T$, the algebra $[\xi^T_n, \xi^T_m]$ with a commutator $[A,B] = -i (AB-BA)$ is given by
\begin{equation}
\label{algebra00}
    \begin{aligned}
        [\xi^T_m, \xi^T_n] = \frac{i (m-n) e^{i x^+ (m+n)} \left(\left(m^2+m n+n^2\right) \left(L^4-\eta^2 r^4\right) \partial_-+2 r^2\partial_+\right)}{2 r^2} =\\ i (m-n) e^{i (m+n) x^+} \partial_+-i (m-n)\;\Delta r \;e^{i( m +n)x^+} \left(2 \eta^{3/2} L (m^2+n^2+mn)\partial_-\right) = \\
        (m-n)\xi^T_{n+m} + O(\Delta r),
    \end{aligned}
\end{equation}
where we expanded around $r_*$. Therefore, the leading term on~\eqref{algebra00} generates a Witt algebra for each mode $T_{+,-}$.

Now, considering the bulk vectors, the algebra obtained after expanding around $r_*$ is
\begin{equation}
\label{11}
    \begin{aligned}
        \relax [\xi_{m}, \xi_{n}] =\frac{(m-n) e^{i x^+ (m+n)} \left((m+n) \partial_r+2 i  \left(m n \partial_-+\partial_+\right)\right)}{2}  + O(\Delta r),
    \end{aligned}
\end{equation}
which does not close even at leading order. There is a standard procedure for modifying the algebra in order to get rid of the finite modes preventing the algebra to close. That is made by promoting the algebra bracket's $[,]$ to the ``Barnich-Troessaert $[,]_*$''~\cite{Barnich2009}, defined as
\begin{equation}
    \begin{aligned}
        \relax [\xi_{m}, \xi_{n}]_* = [\xi_{m}, \xi_{n}]  - \underbrace{(\delta_{\xi_{m},g} \xi_{n} - \delta_{\xi_{n},g} \xi_{m})}_{\Xi},
    \end{aligned}
\end{equation}
where $\delta_\xi$ describes the variation of the vector $\xi$ induced by the variation of the metric dependent terms on the vectors. These terms are $g(r) = r$, on $\xi^r$, and $f(r) = \frac{L^4}{2 r^2} - \frac{r^2}{2}$ on $\xi^{t,x}$. We only need to consider the variation of $\delta f(r)$, since $g(r)$ comes from the $\delta g_{rr} = 0$ equation. In fact,
\begin{equation}
    \begin{aligned}
        \delta g_{rr} = 0 \Rightarrow \partial_r g(r) = -\frac{g(r) \partial_r g_{rr}}{2 g_{rr}},
    \end{aligned}
\end{equation}
and therefore
\begin{equation}
    \begin{aligned}
        \partial_r \delta g= \frac{\delta g}{r} + O(\delta g_{rr} = 0) \Rightarrow \delta g = \alpha(t,x) r .
    \end{aligned}
\end{equation}
That is equal to $\xi^r \partial_r g(r) = r \alpha(t,x) \partial_r r = r \alpha(t,x)$, and therefore $\delta g = \xi^r \partial_r g$. The other function depending on the metric is $f(r)$. We obtained $f(r)$ from the equation $\delta g_{ri}$, and therefore
\begin{equation}
    \begin{aligned}
        \delta g_{rt,rx} = 0 \Rightarrow f' = r \frac{g_{rr}}{g_{ii}}.
    \end{aligned}
\end{equation}
Then, the variation gives
\begin{equation}
    \begin{aligned}
        \delta f' = \frac{r \delta g_{rr}}{g_{ii}} - \frac{f'}{g_{ii}} \delta g_{ii} = - \frac{f'}{g_{ii}} \delta g_{ii}.
    \end{aligned}
\end{equation}
Since $\delta g_{rr} = 0$ and $\delta g_{ii} = \xi^r \partial_r g_{ii} + 2 g_{ii} \partial_i \xi^i$, we obtain
\begin{equation}
    \begin{aligned}
        \delta f' = -f'(\alpha(t,x) r \frac{g'_{ii}}{g_{ii}} + \partial_i F_i) + O(\Delta r).
    \end{aligned}
\end{equation}
Now, integrating over $r$ gives
\begin{equation}
    \begin{aligned}
        \delta f = -\alpha(t,x)\left ( \frac{L^4}{r^2} + \frac{r^4}{L^2} \right) +O(\Delta r)
    \end{aligned},
\end{equation}
and the first term is simple equals to $\xi^r \partial_r f(r)$,
\begin{equation}
    \begin{aligned}
        \xi^r \partial_r f(r) = r \alpha(t,x) \partial_r \left(\frac{L^2}{2r^2} - \frac{r^2}{2L^2} \right) = - \frac{L^4 + r^4}{L^2 r^2} \alpha(t,x).
    \end{aligned}
\end{equation}
Therefore, the new term in the algebra is $\delta_{\xi_n} \xi_m = m^2 e^{imx^+} \delta_n f(r) \partial_- -\frac{1}{2} im e^{imx^+} \delta_n g(r) \partial_r$, with $\delta f(r) = \xi^r \partial_r f(r)$ and $\delta g(r) = \xi^r \partial_r g(r)$. That gives, with $\alpha(t,x) = - \frac{1}{2} T_+(x^+)'$ as $T^-=0$,
\begin{equation}
    \begin{aligned}
        \delta_{\xi_m,g} \xi_{n} = i\frac{L^2 m^2 n \left(r^4+L^4\right)e^{i x^+ (m+n)} \partial_-}{2r^2} + \frac{1}{4} m n r^3 \alpha(t,x) e^{i x^+ (m+n)} \partial_r, \\ \delta_{\xi_{n},g} \xi_{m}  = i\frac{L^2 m n^2 \left(r^4+L^4\right)e^{i x^+ (m+n)} \partial_-}{2r^2}+ \frac{1}{4} m n r^3 \alpha(t,x) e^{i x^+ (m+n)} \partial_r.
    \end{aligned}
\end{equation}
The $\partial_r$ components of $\delta \xi$ do not contribute to the algebra, as that term is symmetric on $n,m$ exchange. Therefore, we obtain
\begin{equation}
\label{Xi}
    \begin{aligned}
        \Xi = \frac{i m n \left(r^4+L^4\right) (m-n) e^{i x^+ (m+n)} \partial_-}{2 r^2}.
    \end{aligned}
\end{equation}
We expand~\eqref{Xi} around $r = L$, to get
\begin{equation}
\label{22}
    \begin{aligned}
        \Xi = i L^2 \;m n (m-n) e^{i x^+ (m+n)} \;\partial_- + O(\Delta r).
    \end{aligned}
\end{equation}
Therefore, the leading order of the above cancels with the $\partial_r$ term on~\eqref{11}, giving
\begin{equation}
    \begin{aligned}
     \relax [\xi_{m}, \xi_{n}]_* = \frac{(m-n) e^{i x^+ (m+n)} \left(L(m+n)\partial_r+2 i  \partial_+ \right)}{2 }= (m-n) \xi_{m+n} + O(\Delta r).
    \end{aligned}
\end{equation}
We have therefore obtained the Witt algebra,
\begin{equation}
    \begin{aligned}
        \relax [\xi_{m}, \xi_{n}]_* = (m-n) \xi_{m+n} + O(\Delta r).
    \end{aligned}
\end{equation}
As mentioned above, a similar algebra is obtained for $\xi_2(T_-)$. Thus, so far, we have Witt $\times$ Witt for the ASG. To determine whether the Witt algebra can be extended to the Virasoro, we need to evaluate the conserved charges obtained from the set of vectors we have derived. From them, we can find the central charge of the algebra. 

We consider the Brown-York stress tensor we mentioned before. As we explained in Section~\ref{brown}, the action is modified as follows
\begin{equation}
    \begin{aligned}
        S = S_0 + \frac{1}{8 \pi G} \int_{\partial M} d^{d-1} x \; \sqrt{h} e^{-2\phi} K,
    \end{aligned}
\end{equation}
and consequently, the energy-momentum tensor is
\begin{equation}
\label{tijc}
    \begin{aligned}
        T_{ij}^{(s)} = \frac{e^{-2\phi}}{8 \pi G} (-K_{ij} + K \gamma_{ij} + 2 \gamma_{ij} n^{\mu} \nabla_{\mu} \phi).
    \end{aligned}
\end{equation}
To obtain the conserved charge, we integrate over the internal space $S^3 \times T^4$. We can ignore that overall factor, since we want to compare with the undeformed case (with constant dilaton) which has the same internal space. Then, we vary $S$ with respect to the metric. By definition, we have
\begin{equation}
    \begin{aligned}
        \delta S = \frac{1}{2} \int_{\partial M} d^2 x  \sqrt{\gamma}\; T^{(s)ij} \; \delta \gamma_{ij} =\int_{\partial M} d^2 x \sqrt{\gamma} T^{(s)ij} \nabla_i \xi_j,
    \end{aligned}
\end{equation}
where we used $\delta \gamma_{ij} = \nabla_i \xi_j + \nabla_j \xi_i$. Thus, integrating by parts,
\begin{equation}
\label{delta ss}
    \begin{aligned}
        \delta S = \int_{\partial M} d^2 x \sqrt{\gamma}\nabla_i( T^{(s)ij} \xi_j) - \int d^2 x \sqrt{\gamma}  \nabla_i T^{(s)ij}\xi_j.
    \end{aligned}
\end{equation}
Now, the next step in pure Einstein gravity would be to use $\nabla_i T^{(s)ij} = 0$, which would provides an integration of a total divergence term, where after Stokes' theorem it gives the conserved charges. In the present case, however, $\nabla_i T^{ij} \neq 0$ even at leading order in $\Delta r$. This non-conservative arises from the presence of matter fields in the action ($H_3, F_1$, etc). Consequently, the standard analysis of the charge phase space cannot be straightforwardly extended to the present model.

Although a more detailed calculation involving the field strengths would be required for a complete treatment, we can adopt a simpler approach to illustrate how the anomalous central term and the Virasoro$\times$Virasoro algebra arises. To this end, we take advantage of the fact that our $T^{(s)}$ energy-momentum tensor is pure-trace at leading order in $O(\Delta r)$. Then, we can find a modified energy-momentum tensor $\hat{T}$ with a conserved flux by imposing a traceless condition.

Defining the modified energy-momentum tensor as
\begin{equation}
    \begin{aligned}
        \hat{T}_{ij} = T^{(s)}_{ij} - \frac{\gamma_{ij}}{2} T^{k(s)}_{\; k},
    \end{aligned}
\end{equation}
we obtain
\begin{equation}
    \begin{aligned}
        \hat{T}^{k(s)}_{\; k} = 0,
    \end{aligned}
\end{equation}
and
\begin{equation}
\begin{aligned}
\nabla_i(\hat T^{ij}\xi_j)
=(\nabla_i\hat T^{ij})\xi_j+\frac{1}{2} \hat T^{ij}\nabla_{(i}\xi_{j)},
\end{aligned}
\end{equation}
At $r=r_*$, $f(r_*)=0$, so $\xi$ is a conformal
Killing vector of $\gamma_{ij}$, $\nabla_{(i}\xi_{j)}=\tfrac12 \gamma_{ij}\nabla\cdot\xi$, and the second term vanishes
because $\hat T^{ij}\gamma_{ij}=0$. Moreover $\delta \gamma_{\pm\pm}|_{r_*}=0$, so $h=-e^{2\omega}dx^+dx^-$ and
\begin{equation}
\begin{aligned}
\label{tijjj}
\nabla_i (\hat{T}^{ij}) = \nabla^i\hat T_{i\pm}=\gamma^{+-}\partial_{\mp}\hat{T}_{\pm\pm},
\end{aligned}
\end{equation}
where we used
\begin{equation}
    \begin{aligned}
\nabla^iT_{i+}=\gamma^{+-}\big(\nabla_-\hat{T}_{++}+\nabla_+\hat{T}_{-+}\big),\quad
\nabla_-\hat{T}_{++}=\partial_-\hat{T}_{++},\\
\nabla_+\hat{T}_{-+}=\partial_+\hat{T}_{+-}-2\partial_+\omega\hat{T}_{+-},\\
\frac12\partial_+\hat{T}=\partial_+\big(\gamma^{+-}\hat{T}_{+-}\big)=\gamma^{+-}\big(\partial_+\hat{T}_{+-}-2\partial_+\omega\hat{T}_{+-}\big),
    \end{aligned}
\end{equation}
and therefore, if at leading order $T_{\pm \pm}$ and its variation are holomorphic/antiholomorphic functions depending only on $x^{\pm}$ respectively,~\eqref{tijjj} would implies that $\nabla_i (\hat{T}^{ij} \xi_j) = 0 + O(\Delta r)$. In fact, as we are going to show now, this is precisely what happens.

Now that we have constructed an energy-momentum tensor which generates a conserved current to leading order in $\Delta r$, we can use the Stokes' theorem on~\eqref{delta ss} to write it in terms of an integration over the boundary (i.e., the boundary of the spatial slice),
\begin{equation}
    \begin{aligned}
        Q(\xi)= \int_{x_i} \sqrt{\sigma} v^i \hat{T}_{ij} \xi^j.
    \end{aligned}
\end{equation}
As explained above, this is also the result obtained in pure Einstein, see ~\cite{Balasubramanian1999} and the original paper by Brown and York~\cite{Brown1992}.

On the chiral coordinates, the metric takes the form
\begin{equation}
\label{1448}
    \begin{aligned}
        ds^2 = -f(r_*) dx^+ dx^-.
    \end{aligned}
\end{equation}
For $v^i = x$, $\sqrt{\sigma} = f(r_*)$. The normal vector to $dt = 0$ is $v = \frac{1}{\sqrt{f(r_*)}}(\partial_+ + \partial_-)$, and therefore $v^+ = v^- = \frac{1}{\sqrt{f(r_*)}}$.

Now, the $\xi$ on the surface $r=r_*$ is given by
\begin{equation}
    \begin{aligned}
        \xi = \xi^+ \partial_+ + \xi^- \partial_- = T_+\partial_+ + T_-\partial_- . 
    \end{aligned}
\end{equation}
and therefore, the integrand on $Q$ responsible for the generation of the algebra is
\begin{equation}
\label{vitije}
    \begin{aligned}
        v^i \hat{T}_{ij} \xi^j = v^+  \hat{T}_{++} \xi^+ + v^- \hat{T}_{--} \xi^-.
    \end{aligned}
\end{equation}
Then, we can obtain the charge. On-shell, $\hat{T}_{\pm} = 0$, and consequently
\begin{equation}
\label{Q}
    \begin{aligned}
        Q[\xi] = \oint dx \left( T_-(x^-) \hat{T}_{--} + T_+(x^+) \hat{T}_{++} \right).
    \end{aligned}
\end{equation}
We know the charges~\eqref{Q} are conserved, as it follows directly from our derivation. The situation is similar to~\cite{Balasubramanian1999} now. We know that each case $T_+ = 0$ and $T_- = 0$ on~\eqref{Q} generates a Virasoro algebra, since
\begin{equation}
    \begin{aligned}
        \hat{T}_{\pm \pm} \to \hat{T}_{\pm \pm} + (2 \partial_{\pm} \xi^{\pm} \hat{T}_{\pm \pm} + \xi^{\pm} \partial_{\pm} \hat{T}_{\pm \pm} ) + \Theta_{\pm \pm},
    \end{aligned}
\end{equation}
where $\Theta_{\pm \pm}$ is obtained from $\delta \hat{T}_{\pm \pm}$, as we show below.

The total variation of $\hat{T}$ can be obtained by parts. The variation of the metric is given by
\begin{equation}
    \begin{aligned}
        \delta \gamma_{++}  = -\frac{L^2 \left(L^4-r^4\right)}{2 \left(L^4+r^4\right)} \partial^3_+ T_+, \quad \delta \gamma_{--} = -\frac{L^2 \left(L^4-r^4\right)}{2 \left(L^4+r^4\right)}\partial^3_- T_-.
    \end{aligned}
\end{equation}
Therefore, for $\gamma_{\pm \pm}$,
\begin{equation}
    \begin{aligned}
        \delta K \gamma_{\pm \pm} \Big |_{\partial^3 T_{\pm}} = n^r\frac{1}{2} ( \gamma^{ij} \partial_r \delta \gamma_{ij} + \delta \gamma^{ij} \partial_r \gamma_{ij} ) \gamma_{\pm \pm} \Big|_{\partial^3 T_{\pm}} = O(\Delta r),\quad
        K \delta \gamma_{\pm \pm} = O(\Delta r), \\
        2 n^r \nabla_r \phi \delta \gamma_{ij}  = O(\Delta r).
    \end{aligned}
\end{equation}
Then,
\begin{equation}
    \begin{aligned}
        \delta K_{++} = \frac{1}{2} n^r\partial_r \delta \gamma_{++} =\frac{2 L^5 r^4 \partial^3_+ T_+(x^+)}{\left(L^4+r^4\right)^2} \Big |_{r=r_*} = \frac{1}{2} L  \;\partial^3_+ T_+, \quad
        \delta K_{--} = \frac{1}{2} L  \partial^3_- T_-.
    \end{aligned}
\end{equation}
Then, combining all these pieces together in the modified energy-momentum tensor, we obtain that
\begin{equation}
    \begin{aligned}
        \delta Q \Big|_{\partial^3} =  \oint dx \left( T_+(x^+) \delta \hat{T}_{++} + T_-(x^-) \delta \hat{T}_{--} \right) = \\
        \frac{e^{-2\phi(r_*)}L}{16 \pi G} \oint dx \left ( T_+(x^+) \partial^3_+ T_+(x^+) + T_-(x^-) \partial^3_- T_-(x^-) \right).
    \end{aligned}
\end{equation}
To obtain one of the central charges, we just need to compare the above term (assuming $T_- = 0$),
\begin{equation}
\label{eq1}
    \begin{aligned}
        \Theta_{++} = \delta_{T_{2+}} Q(T_{1+})|_{\partial^3} = [Q_{T_2+}, Q_{T_1+}]|_{\partial^3} = \frac{L e^{-2\phi(r_*)} }{16\pi G} \oint dx^+ T_{2+}  \partial_+^3 T_{1+},
    \end{aligned}
\end{equation}
with the variation obtained for the canonical 2D CFT central extension,
\begin{equation}
\label{eq2}
    \begin{aligned}
    \frac{c}{24\pi} \oint dx^+ \mathcal{L}_{2+}  \partial_+^3 \mathcal{L}_{1+},
    \end{aligned}
\end{equation}
where $\mathcal{L}_i$ is the Virasoro currents in the $\mathrm{CFT}_2$. Then, equating the overall factor in~\eqref{eq1} and~\eqref{eq2},
\begin{equation}
\label{cef}
    \begin{aligned}
        c = \frac{3Le^{-2\phi(r_*)}}{2G}.
    \end{aligned}
\end{equation}
We can rewrite the central charge in terms of the effective Newton constant. The type IIB supergravity action is
\begin{equation}
    \begin{aligned}
        S_{\mathrm{II}} = \int e^{-2\phi} \frac{d \mathrm{Vol}}{G} (\mathrm{R \sqrt{-g}} + \dots) = \int \frac{d \mathrm{Vol}}{G_{\text{eff}}} ( \mathrm{R \sqrt{-g}}+ \dots),
    \end{aligned}
\end{equation}
and therefore, 
\begin{equation}
\label{gef}
    \begin{aligned}
        \frac{1}{G_{\mathrm{eff}}(r)} = \frac{e^{-2 \phi_0}(1+  \frac{r^4}{L^4})}{G} \Big|_{r=r_*} = \frac{2}{G}, \quad \forall \eta, \;  r_*=L.
    \end{aligned}
\end{equation}
And so, finally
\begin{equation}
\label{c3l}
    \begin{aligned}
        c_{r=r_*} = \frac{3L}{2G_{\text{eff}}(r_*)} =\begin{cases}
            \frac{3L}{G} \quad \forall \eta \neq 0. \\
            \frac{3L}{2G}, \quad \eta =0.
        \end{cases}
    \end{aligned}
\end{equation}
since $G_{\text{eff}} = G_{\eta} = \frac{G}{2}$. As a consistent check, if we recover the explicit $\eta$ interpretation, we would get $e^{-2\phi_0}(1+\eta^2 r^4/L^4)$, and $c$ would reduce to $\frac{3L}{2G}$ for $\eta = 0$~\eqref{c3l}, since we cannot assume $r = \frac{L}{\eta}$ for $\eta$ vanishing. That is not a smooth limit, since the deformed central charge is independent of $\eta$, which was also verified in the picture with $\eta$ explicit in the fields.

Therefore, the diagonal components of the conserved modified energy-momentum tensor are responsible for the anomalous term in the algebra of $\hat{T}_{\pm} (x^{\pm})$. The $\mathrm{T \bar{T}}$ deformation on pure Einstein gravity also retains the Virasoro$\times$Virasoro on $\mathrm{AdS}_3$, with asymptotic mixed boundary conditions (although our boundary condition is weaker) imposed at a generic cutoff $r_c$~\cite{Guica2019}. For their pure gravity model, however, the central charge $c$ is the same, which is expected since it is simple $\mathrm{AdS}_3$ with a surface at fixed radius. The fact that our central charge is twice the undeformed value is quite suggestive. As we noticed throughout the paper, since the UV is closely related to the bosonic superconformal of the IR, the cutoff at $r_*$ could contain information from the $\mathrm{CFT}_2$ at IR and the $\mathrm{CFT}_2$ at UV. However, to assert that would require a full description of the background including the fermionic T-dualities that generally compensates the dilaton flow and recovers the conformal symmetry, but we postpone this discussion for future papers.

\section{Conclusion}

The TsT deformation of $\mathrm{AdS}_3$ provides an interesting setting in which to explore the relations among $\mathrm{T\bar T}$ deformations, their single-trace variant, and holographic radial cutoffs. In this work, we have investigated the TsT-deformed background from the perspective of T dualities and bound-state strings $\mathcal{F}_1^{(p,q)}$, providing an alternative interpretation for the TsT transformation.

In the R-R supported case, the double T-dual background has a distinguished radial scale $r_*=L$, motivating a stringy/supergravity interpretation of the cutoff, but it develops a divergent dilaton that can be resolved by introducing fundamental strings. By contrast, this construction cannot be directly extended to pure NS-NS $\mathrm{AdS}_3$, since the combination entering the double T-dual transformation vanishes identically,
\begin{equation}
\begin{aligned}
g_{tt}g_{xx}+B_{tx}^{2}=0,
\end{aligned}
\end{equation}
leading to a singular background. This degeneracy highlights an important difference between the two backgrounds and calls for a deeper understanding, particularly from the world-sheet perspective.

We have also argued that the UV and IR regions of the deformed geometry are related by a double T-duality, up to a constant shift of the $B$-field, which exchanges momentum and winding charges, similar to Alday-Maldacena prescription. This suggests interpreting $r_*$ not only as the boundary of a fundamental domain of the original background, but also as a mirage of the boundary (borrowing the term from~\cite{Guica2019}) that prevents the double counting of bosonic T-dual descriptions on the RG-flow, while still holding information about it. In fact, precisely at this radial position, assuming mixed conditions for the fields, the supergravity action satisfies 
\begin{equation}
    \begin{aligned}
        \delta S = 0 + O(\Delta r),
    \end{aligned}
\end{equation}
the metric can be seen as a deformation on the conformal Weyl factor,
\begin{equation}
    \begin{aligned}
        ds^2 = \frac{L^2 dr^2}{r^2} + \frac{r^2/L^2}{1+r^4/L^4} \;\left(1 + \omega(x,y) \right)\; \eta_{\mu \nu} d x^{\mu} dx^{\nu} + O(\Delta r),
    \end{aligned}
\end{equation}
and the exterior curvature vanishes,
\begin{equation}
    \begin{aligned}
        K_{ij} = 0 +O(\Delta r),
    \end{aligned}
\end{equation}
indicating that $r_*$ is a special radial position (or energy regime, from the holographic perspective) encoding useful information about the deformed background and its dual QFT. As we obtained in the paper, the Virasoro$\times$Virasoro ASG at this position has a central charge twice that of undeformed $\mathrm{AdS}$. A possible explanation may lie in the fact just mentioned above, i.e, that the UV of the deformed geometry is the Alday-Maldacena dual of its IR. However, a definitive conclusion along these lines would require a full description of the superconformal dual background, including the fermionic dualities.

An important open question concerns the operator dual to the TsT deformation. Our analysis suggests a leading operator of conformal dimension $\Delta=4$, but the different powers of the deformation parameter appearing in the metric and fields indicate that it may involve a nontrivial combination of operators in the undeformed $\mathrm{CFT}_2$, rather than the usual $\mathrm{T\bar T}$ operator alone. Establishing the precise holographic dictionary will require a systematic analysis of the coupled supergravity fluctuations and their boundary data.

Further investigations of entanglement entropy and Wilson loops (with the interface $r=r_*$ working as the boundary), flavor probes (where constant $B_2$ fields generally plays an important role, see~\cite{Sousa2025},~\cite{Filev_2007}), or even black-hole solutions (since the background has a negative heat capacity~\cite{Maldacena1999}, it could be interesting to study how the entropy of that system, BH+environment, is modified when we cut the UV out) could provide additional tests of this picture and clarify the physical role of the two asymptotic regions. Overall, our results provide a stringy motivation for a cutoff scale in $\mathrm{AdS}_3$ and suggest a possible connection between TsT deformations and the holographic $\mathrm{T\bar T}$/cutoff proposal.

\section*{Acknowledgments}

This work was financed by the São Paulo Research Foundation (FAPESP), Brasil. Process Number \#2025/22465-2. The author thanks the foundation for its support and is also grateful
to Professor H. Nastase for his guidance and Pedro Meert, Eggon Viana, Marcelo Barbosa, Dimitrios Chatzis, for their helpful comments. 

\newpage

\appendix

\section{TsT transformation}\label{TsT}

Regarding the NS-NS field, the transformations under T-duality are known as Buscher's rules and were derived in~\cite{Buscher1987}. We reproduce here the equations relevant to our analysis. Performing a T-duality along a coordinate that we label ``1'', the rules for the NS-NS fields are
\begin{equation}
\begin{aligned}
    \tilde{G}_{11} = \frac{1}{G_{11}}, \quad \tilde{G}_{1i} = \frac{B_{1i}}{G_{11}}, \quad
    \tilde{G}_{ij} = G_{ij} - \frac{G_{1i} G_{1j} - B_{1i} B_{1j}}{G_{11}}, \\
    \tilde{B}_{1i} = \frac{G_{1i}}{G_{11}}, \quad
    \tilde{B}_{ij} = B_{ij} + \frac{G_{1i} B_{1j} - B_{1i} G_{1j}}{G_{11}}, \quad
    \tilde{\Phi} = \Phi - \frac{1}{2} \log G_{11}.
\end{aligned}
\end{equation}
For the R-R fields \cite{Meessen1998} the rules consist of mappings among fields in type IIB to type IIA or vice-versa,
\begin{equation} \begin{aligned} \widetilde{C}^{(n)}_{\mu_1\cdots\mu_{n-1}y} &= C^{(n-1)}_{\mu_1\cdots\mu_{n-1}} -(n-1) \frac{ C^{(n-1)}_{[\mu_1\cdots\mu_{n-2}|y|} G_{\mu_{n-1}]y} }{G_{yy}}, \\[6pt] \widetilde{C}^{(n)}_{\mu_1\cdots\mu_n} &= C^{(n+1)}_{\mu_1\cdots\mu_n y} -nC^{(n-1)}_{[\mu_1\cdots\mu_{n-1}} B_{\mu_n]y}  -n(n-1) \frac{ C^{(n-1)}_{[\mu_1\cdots\mu_{n-2}|y|} B_{\mu_{n-1}|y|} G_{\mu_n]y} }{G_{yy}}. 
\end{aligned} \end{equation}
The TsT transformation then consists of performing the preceding transformation, shifting another (isometric) coordinate, and then applying the T-duality rules again. This is a possible approach, but is cumbersome to implement explicitly and so we decided to follow the general rules for a TsT transformation derived in \cite{Imeroni2008}. There, the matrix $\mathcal{M}$ is defined as follows. Let T-dualize over $2$, and shift $3$, then
\begin{equation}
\begin{aligned}
    \mathcal{M} = \Bigl[ 1 - \gamma \left( e_{\alpha 2 \alpha 3} - e_{\alpha 3 \alpha 2} \right) +   \gamma^2 \det \left( \begin{matrix}
    e_{\alpha 2 \alpha 2} & e_{\alpha 2 \alpha 3} \\
    e_{\alpha 3 \alpha 2} & e_{\alpha 3 \alpha 3}
    \end{matrix} \right) \Bigr
    ]^{-1}.
\end{aligned}
\end{equation}
Using this element, the transformations of the NS-NS fields under TsT, defining $e = B + g$, are
\begin{equation}
\begin{aligned}
    \tilde{\epsilon}_{MN} = \mathcal{M} \Bigl\{ \epsilon_{MN} - \gamma \left[ \det \left( \begin{matrix}
    e_{\alpha 2 \alpha 3} & e_{\alpha N} \\
    e_{M \alpha 3} & e_{MN}
    \end{matrix} \right) \right] - \det \left( \begin{matrix}
    e_{\alpha 3 \alpha 2} & e_{\alpha N} \\
    e_{M \alpha 2} & e_{MN}
    \end{matrix} \right) \\
    + \gamma^2 \det \left( \begin{matrix}
    e_{\alpha 3 \alpha 2} & e_{\alpha 2 \alpha 3} & e_{\alpha 2 N} \\
    e_{\alpha 2 \alpha 3} & e_{\alpha 2 \alpha 3} & e_{\alpha 3 N} \\
    e_{\alpha 3 \alpha 3} & e_{M \alpha 3} & e_{MN}
    \end{matrix} \right) \Bigr\}, \qquad    e^{2 \tilde{\phi}} = M e^{2\phi}.
\end{aligned}
\end{equation}
For the R-R fields,
\begin{equation}
\begin{aligned}
    F_1 = f_1 + \gamma \left[ f_3 + f_1 \wedge b \right]_{[\alpha^2] [\alpha^3]}, \\
    F_3 + F_1 \wedge B = f_3 + f_1 \wedge b + \gamma \left[ f_5 + f_3 \wedge b + \frac{1}{2} f_1 \wedge b \wedge b \right]_{[\alpha^2] [\alpha^3]}, \\
    F_5 + F_3 \wedge B + \frac{1}{2} F_1 \wedge B \wedge B = f_5 + f_3 \wedge b + \frac{1}{2} f_1 \wedge b \wedge b \\
    + \gamma \left[ f_7 + f_5 \wedge b + \frac{1}{2} f_3 \wedge b \wedge b + \frac{1}{6} f_1 \wedge b \wedge b \wedge b \right]_{[\alpha^2] [\alpha^3]},
\end{aligned}
\end{equation}
where the bracketed indices denote contraction.

\section{Type IIB action and equation of motion}\label{sugra}

The convention we use in this article to check whether the type IIB background is a solution in this article is the same as in \cite{Itsios2012}, and so we simply reproduce the important equations here.
\begin{equation}
    \begin{aligned}
        S_{\mathrm{IIB}} = \frac{1}{2\kappa^2} \int\Bigl( \sqrt{-g}  e^{-2\phi} \left[ \left( R + 4(\partial \phi)^2 - \frac{1}{2}|H|^2 \right) - \frac{1}{2}\left( |F_1|^2 + |F_3|^2 + \frac{1}{2} |F_5|^2 \right) \right] \\
        -\frac{1}{2} C_4 \wedge H \wedge d C_2 \Bigr),
    \end{aligned}
\end{equation}
where, since we have already included the numerical factors $n!$, $F_p^2 = \frac{1}{p!}F_{\mu_1 \dots \mu_p} F^{\mu_1 \dots \mu_p}$.

The fields are defined as
\begin{equation}\begin{aligned}
    H = d B \quad F_1 = d C_0 \quad F_3 = d C_2 - C_0 H \quad F_5 = d C_4 - H \wedge C_2 + \dots,
\end{aligned}\end{equation}
and the equations of motion are
\begin{equation}\begin{aligned}
    R_{\mu\nu} + 2 D_{\mu} D_{\nu} \Phi - \frac{1}{4} H_{\mu\nu}^2 \\
    = e^{2\Phi} \left[ \frac{1}{2} (F_1^2)_{\mu\nu} + \frac{1}{4} (F_3^2)_{\mu\nu} + \frac{1}{96} (F_5)^2_{\mu\nu} - \frac{1}{48} \eta_{\mu\nu} \left( (F_1^2) + (F_3^2) \right) \right]
\end{aligned}\end{equation}
for the metric, and for the fields,
\begin{equation}\begin{aligned}
    R + 4 \nabla^2 \Phi - 4 (\partial \Phi)^2 - \frac{1}{12} H^2 = 0, \quad d \left( e^{2\Phi} \star H \right) - F_1 \wedge \star F_3 - F_3 \wedge F_5 = 0, \\
    d \star F_1 + H \wedge \star F_3 = 0 , \quad d \star F_3 + H \wedge F_5 = 0 , \quad    d \star F_5 - H \wedge F_3 = 0, \\
    F_5 = \star F_5.
\end{aligned}\end{equation}

\section{UV solution}\label{UVT}

In this section, we verify that our background is a solution of the equations above in the UV. We use a vielbein basis for the p-forms, and where necessary, we provide further details. We first check the equations for the NS-NS fields.

\subsection*{NS-NS equations}

Since the UV metric is $\mathrm{AdS}_3 \times S^3 \times T^4$, and $\mathrm{AdS}_3 \times S^3$ have cosmological constants of opposite signs, we have $R=0$. Since $H_3 = 0$ and
\begin{equation}\begin{aligned}
    (\partial \Phi)^2 = (\partial_r \Phi)^2 g^{rr} = 4 Q_1 Q_5,
\end{aligned}\end{equation}
and
\begin{equation}\begin{aligned}
    \frac{1}{\sqrt{g}} \partial_r (\sqrt{g} g^{rr} \partial_r \phi) = r^3 \partial_r ( \frac{1}{r^3} r^2 \partial_r \phi) = -2 Q_1 Q_5 r^3 \partial_r ( \frac{1}{r^2}) = 4 Q_1 Q_5.
\end{aligned}\end{equation}
Thus, the dilaton equation is satisfied (1/8). As the NS-NS $H_3$ field vanishes along with $F_{3,7}$, the $B_2$ equation is automatically satisfied (2/8).

\subsection*{R-R equations}

We are going to use the vielbein notation, where $e$ satisfies $\eta_{ab} = e_a^{\mu} e_b^{\nu} g_{\mu \nu}$.

The $F_5$ field is $ F_5 = 2 i \eta Q_1 Q_5^2 r^2 \left( e_1\wedge e_4\wedge e_5\wedge e_6\wedge e_7 + e_2\wedge e_3\wedge e_8\wedge e_9\wedge e_{10} \right) $, its exterior derivative is
\begin{equation}\begin{aligned}
    d F_5 = -\frac{4 i \eta Q_1^2 Q_5^3 r^2}{\sqrt{Q_1 Q_5}} e_1\wedge e_2\wedge e_3\wedge e_8\wedge e_9\wedge e_{10} + \\
    4 i \eta Q_1 Q_5^2 \sqrt{Q_1 Q_5}r^2 e_1\wedge e_2\wedge e_3\wedge e_8\wedge e_9\wedge e_{10} = 0,
\end{aligned}\end{equation}
and therefore, $F_5$ is closed. Thus, its equation is satisfied automatically, as $F_3 = H_3 = 0$. The $F_7$ equation is trivial (4/8), and since $H_3$ vanishes, the $F_9$ equation $d F_9 = 0$ (5/8) and the $F_1$ Bianchi identity $d F_1 = 0$ are satisfied (6/8)\footnote{$H_3 = 0$ implies that these p-form fields are closed.}. The same applies to the Bianchi identity for $F_3$ (7/8).

Then, the only equation remaining is the metric. Because the p-form fields are complex, we have
\begin{equation}\begin{aligned}
    (F_1 \star F_1)_{\mu \nu} = - 4 \eta^2 Q_1^2 Q_5^2 r^4 \delta_{\mu,r} \delta_{\nu,r}, \quad (F_5 \star F_5)_{\mu \nu} = 4 \eta^2 Q_1^2 Q_5^2 r^4 (\delta_{\mu}^{25910} - \delta_{\nu}^{134678}),
\end{aligned}\end{equation}
and
\begin{equation}\begin{aligned}
    (F_1 \star F_1) g_{\mu \nu} =  - 4 \eta^2 Q_1^2 Q_5^2 r^4 g_{\mu \nu},
\end{aligned}\end{equation}
together with the fact that
\begin{equation}\begin{aligned}
    R_{\mu \nu} = 2 Q_1 Q_5 \delta_{\mu \nu} ( \delta_{\mu}^{289\;10} - \delta_{\mu}^{13}).
\end{aligned}\end{equation}
Then, substitut verifies that the metric equation of motion is satisfied.

\section{Complex fields}
\label{complx}

Since this can be a common source of confusion, we discuss the complex-valued nature of the R-R fields. The complex $i$ appears frequently because of the initial Wick rotation. As explained above, it is common to write the metric of $D_1/D_5$ with a complex time coordinate $\tau = -i t$, and because $F_3$ has components over $\mathrm{AdS}_3$, it also has a complex value. This is a common characteristic of Euclidean solutions in type IIB, but it can be ``solved'' by simple Wick rotating back. However, because we applied T-duality over the complex time $\tau$, we cannot simply undo this by Wick-rotating back. In fact, that inconvenient feature can be handled in two ways, which we explain in detail now.

We can keep the spacelike time $\tau$ and study the solution as an instanton. In fact, the above solution was written for Minkowski signature, but we can Wick-rotate $t \to i \tau$ to obtain a Euclidean solution and study its properties. Although the factor of $i$ remains in some components of the R-R fields, these are precisely the components that do not generate flux through a compact cycle, $F_1 \sim i r dr$ and $F_5 \sim i r dr \wedge \mathrm{T^4}$. Therefore, the model also has a flux that is real, as we are going to discuss soon.

If we retain the Minkowski signature, then the fields $F_1$ and $F_5$ are purely complex, as $i$ is an overall factor. One way of bypassing the complex values of the field while still preserving the Minkowski signature is by performing the analytic continuation $F_i \to i \mathcal{F}_i$. Under this transformation, all the fields become real, but the background is promoted to be a solution of type $\mathrm{IIB}^{*}$ supergravity, defined by Hull~\cite{Hull1998}. In that paper, Hull defined what is called $\mathrm{(IIA,IIB)}^*$ supergravity theories. They are obtained by performing a T-duality over the time direction, and for this reason, we expect such a model to arise here. 

\section{Supersymmetry analysis}\label{SUSY}

We now analyze the type IIB supersymmetry variations. In particular, we consider the dilatino and gravitino equations,
\begin{equation}\begin{aligned}
\delta\lambda = \left(\Gamma^\mu\partial_\mu\Phi + \frac{1}{2\cdot3!}H_{\mu\nu\lambda}\Gamma^{\mu\nu\lambda}\sigma_3 - e^\Phi\left(F_\mu\Gamma^\mu(i\sigma_2) + \frac{1}{2\cdot3!}F_{\mu\nu\lambda}\Gamma^{\mu\nu\lambda}\sigma_1\right)\right)\epsilon,
\end{aligned}\end{equation}
and
\begin{equation}\begin{aligned}
\delta\Psi_\mu = \partial_\mu\epsilon + \frac{1}{4}\omega^{ab}_\mu\Gamma_{ab}\epsilon + \frac{1}{4\cdot2!}H_{\mu\nu\lambda}\Gamma^{\nu\lambda}\sigma_3\epsilon \\
+\frac{e^\Phi}{8}\left(F_\nu\Gamma^\nu(i\sigma_2) + \frac{1}{3!}F_{\nu\lambda\rho}\Gamma^{\nu\lambda\rho}\sigma_1 + \frac{1}{2\cdot5!}F_{\nu\lambda\rho\sigma\tau}\Gamma^{\nu\lambda\rho\sigma\tau}(i\sigma_2)\right)\Gamma_\mu\epsilon.
\end{aligned}\end{equation}
We already analyzed the dilatino equation above. Now, we consider the $W$ equation. Suppose we have a system with three matrices $A_i$. The set $S = (A_1, A_2, A_3)^T$ has rank $3$, and therefore the only possible solution for $A_i v = 0$ is for $v$ to be the zero vector (spinor, for our specific case). On the other hand, for another set $S' = (B_1, B_2, B_3)$ of rank 2, there exists a nonzero vector such that $B_i v = 0$. This follows from the nullity-rank theorem. In the present case, the null space of the matrix system is spanned by $v = (-1,1,0)^T$.

Thus, for our system of equations $\mathcal{M}' = \binom{\mathcal{M}}{M}$, where $\mathcal{M}$ is the $45\times1$ column matrix made of $W_i$ and $M$ is~\eqref{Minitial}, the null space is eight-dimensional and is spanned by eight spinors $\epsilon_i, \quad i \in \left(1, \dots 8 \right)$, that can be written as
\begin{equation}\begin{aligned}
    \epsilon = \sum_i \epsilon_i \chi_i.
\end{aligned}\end{equation}
Explicitly, the $64$ spinor $\epsilon$ is
\begin{equation}\begin{aligned}
    \epsilon = \begin{pmatrix}
        -i \xi \\
        \xi
    \end{pmatrix},
\end{aligned}\end{equation}
where $\xi$ is the $32$ column matrix,
\begin{equation}\begin{aligned}
\label{chi}
\xi = \begin{pmatrix}
0_5 \\
\chi_8\\
\chi_7\\
0_2 \\
\chi_6\\
\chi_5\\
0_6 \\
\chi_4\\
\chi_3\\
0_{10} \\
\chi_2\\
\chi_1\\
0
\end{pmatrix}^T.
\end{aligned}\end{equation}
In fact, we could have demonstrated that by means of projections. The dilatino equation is
\begin{equation}\begin{aligned}
    \delta \lambda = f_1(r) \Gamma_r \epsilon,
\end{aligned}\end{equation}
since both $\phi$ and $F_1$ depend only on $r$. Writing $\epsilon$ in the double cover
\begin{equation}\begin{aligned}
    \epsilon = \begin{pmatrix}
        \epsilon_1 \\
        \epsilon_2
    \end{pmatrix},
\end{aligned}\end{equation}
we see $\delta \lambda = 0$ is satisfied if
\begin{equation}\begin{aligned}
    \left( (\mathbf{1} - \sigma_2) \otimes \Gamma_r \right) \begin{pmatrix}
        \epsilon_1 \\
        \epsilon_2
    \end{pmatrix} = 0.
\end{aligned}\end{equation}
This condition does not eliminate all the degrees of freedom in $\epsilon$, because $1-\sigma_2$ is singular, $\det (1-\sigma_2) = 0$. Then, we can write $\epsilon$ as
\begin{equation}\begin{aligned}
    \epsilon = \left( (1 + \sigma_2) \otimes \mathbf{1}_{32} \right) \begin{pmatrix}
        \epsilon_1 \\
        \epsilon_2
    \end{pmatrix} = \begin{pmatrix}
        -i \xi \\
        \xi
    \end{pmatrix}.
\end{aligned}\end{equation}
Thus, half of the supersymmetry has been broken so far, and the two a priori independent spinors are now related via $\epsilon_1 = -i \epsilon_2$. To constrain further, we make the following ansatz,
\begin{equation}\begin{aligned}
    \xi = \xi(r,\Omega_3).
\end{aligned}\end{equation}
We make this ansatz because we expect the Killing spinor to be independent of time. Since we perform Wick rotations between $t$ and $\tau$ throughout the paper, we treat the $t$ and $x$ directions symmetrically. Moreover, the torus in the supergravity background does not play a prominent role in it, and we expect $\xi$ to not be dependent on it. This has interesting implications for the $\delta \psi_i$ equation, where $i$ stands for the torus coordinates. Since $\partial_i \psi_j = 0$ and $\omega_j = 0$,
\begin{equation}\begin{aligned}
\label{deltapsii}
    \delta \psi_i = \left ( \frac{e^\Phi}{8}\left(F_\nu\Gamma^\nu + \frac{1}{2\cdot5!}F_{\nu\lambda\rho\sigma\tau}\Gamma^{\nu\lambda\rho\sigma\tau}\right) (i\sigma_2) \Gamma_j  \right)\epsilon.
\end{aligned}\end{equation}
Using the identity satisfied by our particular spinor,
\begin{equation}\begin{aligned}
    \left (\Gamma_{r T_4} - \Gamma_{\mathrm{tx} S^3} \right) (i \sigma_2) \epsilon = 0,
\end{aligned}\end{equation}
the above reduces to the simple equation
\begin{equation}\begin{aligned}
     \left ( \epsilon - \frac{f}{F_r} \tilde{\Gamma}_{T_4} \epsilon  \right).
\end{aligned}\end{equation}
As we are using the convention $Q_{1,5} = 1$, $f= F_r$, the above can be written as
\begin{equation}\begin{aligned}
    \alpha - \Gamma_{1234} \alpha = P_{1234} \alpha = 0,
\end{aligned}\end{equation}
where $P_{1234}$ is a projector, as can be verified from $P^2 = P$. A similar projection happens for $(t,x)$, and ultimately we are left with $16$ real components. Solving the remaining equations, which now introduce dynamics for the spinor, reduces the number of independent real components to eight.

The equations of motion along $r$ and $\Omega_3$ mix $\chi_p$ and $\chi_{p-2}$, as follows
\begin{equation}\begin{aligned}
\label{ch8ch6}
    \begin{pmatrix}
        \chi_8 \\
        \vdots \\
        \chi_6 
    \end{pmatrix} = \begin{pmatrix} -e^{-\frac{i}{2}(\phi_2-\psi)}\sqrt{r}\left(a_1  \cos\frac{\phi_1}{2}+ia_2e^{i\phi_2}\sin\frac{\phi_1}{2}\right)\\
    \vdots \\
-e^{-\frac{i}{2}(\phi_2+\psi)}\sqrt{r}\left(a_2e^{i\phi_2}\cos\frac{\phi_1}{2}+ia_1\sin\frac{\phi_1}{2}\right) \end{pmatrix}.
\end{aligned}\end{equation}
As one can see from~\eqref{ch8ch6}, we have two real degrees of freedom, $a_i$, for each pair of spinor. 

The above expression can be decomposed in terms of elements of $\mathrm{SU}(2)$. In fact, since part of the global R-symmetry originates from the internal part $S^3$ of the metric, the isometry Lie-algebra is $\mathrm{so}(4) \cong \mathrm{su}(2) \times \mathrm{su}(2)$. A generic $\mathrm{SU(2)}$ group element can be expressed in terms of three Euler angles,
\begin{equation}
    \begin{aligned}
        \exp\left(\frac{i\psi}{2}\sigma_3\right) = \begin{pmatrix} e^{\frac{i\psi}{2}} & 0 \\ 0 & e^{-\frac{i\psi}{2}} \end{pmatrix},
\exp\left(\frac{i\phi_1}{2}\sigma_1\right) = \begin{pmatrix} \cos\frac{\phi_1}{2} & i\sin\frac{\phi_1}{2} \\ i\sin\frac{\phi_1}{2} & \cos\frac{\phi_1}{2} \end{pmatrix}, \\
\exp\left(-\frac{i\phi_2}{2}\sigma_3\right) = \begin{pmatrix} e^{-\frac{i\phi_2}{2}} & 0 \\ 0 & e^{\frac{i\phi_2}{2}} \end{pmatrix}.
    \end{aligned}
\end{equation}
Thus, making use of the rotation operator $U(\phi_1, \phi_2, \psi) = \exp(i \frac{\psi}{2} \sigma_3 ) \exp(i \frac{\phi_1}{2} \sigma_1) \exp(-\frac{i \phi_2}{2} \sigma_2)$, the spinor can be written as
\begin{equation}
    \begin{aligned}
\begin{pmatrix} \chi_8 \\ \chi_6 \end{pmatrix} = -\sqrt{r}  U(\phi_1, \phi_2, \psi) \begin{pmatrix} a_1 \\ a_2 \end{pmatrix}.
    \end{aligned}
\end{equation}
The same expression holds for $\chi_7, \chi_5$. For $\chi_{4,2}$ and $\chi_{3,1}$, we instead obtain
\begin{equation}
    \begin{aligned}
        \begin{pmatrix}
            \chi_4 \\
            \chi_2
        \end{pmatrix}
=
\sqrt{r}
\begin{pmatrix}
e^{\frac{i}{2}(\phi_2+\psi)}\cos\frac{\phi_1}{2}
&
e^{-\frac{i}{2}(\phi_2-\psi)}\sin\frac{\phi_1}{2}
\\
-ie^{\frac{i}{2}(\phi_2-\psi)}\sin\frac{\phi_1}{2}
&
ie^{-\frac{i}{2}(\phi_2+\psi)}\cos\frac{\phi_1}{2}
\end{pmatrix}
\begin{pmatrix}
a_5\\[2pt]
a_6
\end{pmatrix},
    \end{aligned}
\end{equation}
which can be written in terms of an element of $U(2)$,
\begin{equation}
    \begin{aligned} 
        \begin{pmatrix}
            \chi_4 \\
            \chi_2
        \end{pmatrix} = \sqrt{r} \exp( \frac{i (\pi+2\psi) }{4}) U(\phi_1, -\phi_2+ \frac{\pi}{2},-\pi) 
    \end{aligned} \begin{pmatrix}
        \chi_4 \\
        \chi_2
    \end{pmatrix}.
\end{equation}
Then, in summary, we have $\epsilon = \begin{pmatrix}
    -i \xi \\
    \xi
\end{pmatrix}$, with $\xi$ given by~\eqref{chi} and $\chi_i, \quad i \in 1, \dots, 8$ related by 8 real supercharges (related to the supersymmetry, not including those related to the conformal supersymmetric partner) and transforming under $\mathrm{SU}(2) \times U(2)$,
\begin{equation}
    \begin{aligned}
        \begin{pmatrix}
            \chi_8 \\
            \chi_6 \\
            \chi_7 \\
            \chi_5 \\
        \end{pmatrix} = - \sqrt{r} (\mathbb{I}_{2 \times 2} \otimes U(\phi_1, \phi_2, \psi)) \begin{pmatrix}
            a_1 \\
            a_2 \\
            a_3 \\
            a_4 \\
        \end{pmatrix}, \\
        \begin{pmatrix}
            \chi_4 \\
            \chi_2 \\
            \chi_3 \\
            \chi_1 \\
        \end{pmatrix} =  \sqrt{r} (\mathbb{I}_{2 \times 2} \otimes  \exp( \frac{i (\pi+2\psi) }{4}) U(\phi_1, -\phi_2+ \frac{\pi}{2},-\pi) \begin{pmatrix}
            a_5 \\
            a_6 \\
            a_7 \\
            a_8 \\
        \end{pmatrix}.
    \end{aligned}
\end{equation}
From the point of view of dual field theory, we have a $d=2$ model with $\mathcal{N}=(4,4)$ supersymmetry, an $SU(2) \times U(2)$ symmetry, and a gauge group $SU( N_1) \times SU( N_5)$. Imposing the Majorana conditions then determines the number of degrees of freedom. The Majorana condition implies that $a_1 = a_2, \quad a_3 = a_4, \quad a_5 = a_6$ and $a_7 = a_8$. This gives a total of four on-shell spinorial degrees of freedom, or eight off-shell degrees of freedom, which is consistent with the literature.

\bibliographystyle{plain} 
\bibliography{bib} 

\end{document}